\documentclass{interact}
\usepackage{epstopdf}
\usepackage[caption=false]{subfig}
\usepackage{color}
\usepackage{multirow}
\usepackage[numbers,sort&compress]{natbib}
\usepackage{enumitem}   
\usepackage{mathtools}
\usepackage{amssymb}
\usepackage{color}
\usepackage{bm}
\usepackage{bbm}
\usepackage{amsmath} 
\usepackage{url}
\usepackage{graphicx}
\usepackage{stfloats}
\usepackage{algorithm}
\usepackage{algpseudocode}
\usepackage{appendix}
\usepackage{amsfonts}
\usepackage{amsthm}
\usepackage{array}
\usepackage{arydshln}
\usepackage{hyperref}
\bibpunct[, ]{[}{]}{,}{n}{,}{,}

\makeatletter
\def\NAT@def@citea{\def\@citea{\NAT@separator}}
\makeatother
\theoremstyle{plain}

\theoremstyle{definition}

\theoremstyle{remark}

\begin{document}
\articletype{ARTICLE TEMPLATE}
\title{Fast Mixture Modelling Using Symmetric $\alpha$-Stable Distribution}
\author{
\name{Mahdi Teimouri \textsuperscript{*}\thanks{Corresponding author: Mahdi Teimouri. Email: mahdiba2001@gmail.com}}
\affil{\textsuperscript{*}Department of Statistics, Faculty of Science and Engineering, Shahid Fallahi St., Gonbad Kavous University, Gonbad Kavous, Iran. Email: mahdiba2001@gmail.com}}
\maketitle
\begin{abstract}
Heavy tail mixture models are becoming increasingly used for modelling univariate and multivariate data gathered from a wide range of random processes. This work introduces a method for fast implementing the ECME algorithm as an extension of expectation-maximization (EM) algorithm for parameter estimation of the finite mixture of non-Gaussian $\alpha$-stable distributions as a heavy tailed model. The proposed ECME algorithm works much faster than the existing Monte Carlo EM algorithm developed for this mixture model. Some theoretical results in this direction are presented and performance of the proposed ECME algorithm in the case of small sample size is demonstrated. Illustrations, both of the simulation and real data application, are given in presence of the Student's $t$ mixture model as a competitor. Extension to the multivariate case is discussed and then presented that is crucial for clustering application.
\end{abstract}
\section{Introduction}
Let $X_1,\cdots,X_n$ denote a sequence of $n$ independent random variables with common distribution. The generalized central limit theorem states that $\alpha$-stable is the only distribution of the normalized sum $Y_n=X_1+\cdots+X_n$ when $n\rightarrow \infty$. If ${\text{Var}}(X_i)<\infty$, then the central limit theorem guarantees that distribution of the normalized $Y_n$ is asymptotically normal (Gaussian). The goodness-of-fit diagnostics for data sets gathered from some study fields, e.g. economics, finance, and signal processing demonstrate that ${\text{Var}}(X_i)$ can be large (infinite) due to the fact that $X_i$s themselves have impulsive nature or added by an impulsive (heavy tail) noise. However, in this case distribution of $Y_n$ is in domain of attraction of non-Gaussian $\alpha$-stable distribution and therefore the Gaussian distribution is not suitable for modelling data of such types. For a useful accounts of $\alpha$-stable distribution, the reader is referred to the monograph by \cite[Chapter 2]{nolan2003stable} and references therein. Though the class of non-Gaussian $\alpha$-stable distributions has attracted much attention in practice, however almost all of members of this class suffer from lack of an explicit expression for probability density function (PDF). In general, the class of $\alpha$-stable distributions is introduced in terms of its characteristic function (CF) that is, see \citep{taqqu1994,nolan1998parameterizations}:
\begin{eqnarray}\label{chf}
\displaystyle
 \ \phi(t)=\left\{\begin{array}{r}
\exp\Bigl\{-\lvert \gamma t \rvert^\alpha\left[1-i\beta 
\mathrm{s}(t)\tan\bigl(\pi \frac{\alpha}{2}\bigr)\right]+i t\delta\Bigr\},~ \mathrm{{if}}\ \alpha \ne 1,
\\
\exp\Bigl\{-\lvert \gamma t \rvert \bigl[1+i\beta\mathrm{s}(t) \frac{2}{\pi} \log \lvert t \rvert \bigr]+i t\delta\Bigr\},~~~~~ \mathrm{if}\ \alpha= 1,
\end{array} \right.
\end{eqnarray}
where $i^{2}=-1$ and ${s(t)}$ is the well-known sign function which is -1, 0, and +1 for $t<0$, $t=0$, and $t\geq 0$, respectively. We note that there are different forms (parameterizations) for the CF of $\alpha$-{stable} distribution, however representation (\ref{chf}), referred to as the $S_{1}$-parameterization, is the most commonly used. We write $Y\sim S(\alpha, \beta, \gamma, \delta)$ to say that random variable $Y$ follows an $\alpha$-stable distribution with CF given by (\ref{chf}). 
\par In CF (\ref{chf}), parameter $\alpha \in (0,2]$ that is known as index of stability (or tail index), determines the tail thickness of the $\alpha$-stable distribution. If $\alpha \leq 1$, then $E(Y)$ is not finite. If $1<\alpha <2$, then ${\text{E}}(Y)$ exists, but ${\text{Var}}(Y)$ is not finite. As mentioned earlier, when $\alpha < 2$, we have the non-Gaussian $\alpha$-stable distribution. In the case of Gaussian ($\alpha=2$), then the tail thickness of $\alpha$-stable PDF becomes the smallest while smaller values of $\alpha$ yield thicker tail for the PDF.   
\par Parameter $\beta \in [-1, 1]$ determines the degree of skewness. The values of -1, 0, and 1 for $\beta$ correspond to totally skewed to the left, symmetrical, and totally skewed to the right for the PDF of this family, respectively. It is worth to note that when $\alpha \rightarrow 2$, then parameter $\beta$ is meaningless, as may be seen from (\ref{chf}), and hence the corresponding $\alpha$-stable distribution tends to become symmetric. If $\beta=0$, then we have the class of symmetric $\alpha$-stable (S$\alpha$S) distributions. We mention that $S(\alpha<1,\beta=1, \gamma, \delta=0)$ is a sub-class of $\alpha$-stable distributions with support $[0, \infty)$ and hence is known as the family of positive $\alpha$-stable distributions. Hereafter, the sub-class $S(\alpha/2,1, [\cos(\pi \alpha/4)]^{2/\alpha}, 0)$ is shown by P$\alpha$S.
\par The scale ($\gamma \in \mathbb{R}^{+}$) and location ($\delta \in \mathbb{R}$) parameters of this family do not play the role of standard deviation and mean, respectively, unless $\alpha=2$ (Gaussian case). 
Some solid theoretical and empirical evidence in fields such as signal processing and finance show that the class $S(\alpha,0, \gamma, \delta)$ 
is a suitable model for data observed from these fields. There are several approaches for estimating parameters of symmetric and non-symmetric $\alpha$-stable distribution, see \citep[Chapter 4]{nolan2003stable}. Finding the maximum likelihood estimator (MLE) of $\alpha$-stable distribution is not a simple task since there is no explicit form for its PDF. However, nice properties of the MLE are encouraging enough to merit further investigations. To this end, package STABLE \citep{nolan2001maximum} computes the MLE of the $\alpha$-stable distribution accurately and quickly using the spline approximation for {\color{blue}{$\alpha\geq 0.4$}}. However, this approach is not applicable for the finite mixture of $\alpha$-stable distributions. The MLE for the finite mixture of the S$\alpha$S distributions has been computed in \cite{teimouri2018algorithm} through an extension of the expectation-maximization (EM) algorithm \citep{dempster1977maximum} referred to as the Monte Carlo EM (MCEM) algorithm, see \cite{teimouri2018algorithm}. However, the proposed method in \cite{teimouri2018algorithm} is computationally intensive and further not applicable when sample size is small. In this work, we simply circumvent these two weaknesses of the method proposed in \cite{teimouri2018algorithm}. 
\par The structure of this work is as follows. Section \ref{mle} gives the main result, that is finding MLE of the finite mixture of S$\alpha$S distributions. Further brief discussions, including the fast computing for the PDF of S$\alpha$S distribution, initializing the proposed EM algorithm, selecting a suitable model, determining the stopping criterion, assessing the behavior of the proposed approach for sample of small size, and computing the asymptotic standard error are given in Section \ref{diss}. The performance of the proposed method, through simulation study and real data analysis, will be demonstrated in Section \ref{sim}. We conclude this work in Section \ref{con}.  
\section{Maximum likelihood estimator}\label{mle}
For random variable $Y\sim S(\alpha,0, \gamma, \delta)$, it follows from \cite{taqqu1994} that
\begin{align}\label{rep-pdf}
{{Y}}\mathop=\limits^d \sqrt{2U} {Z}+{\delta},
\end{align}
where $U\sim$ P$\alpha$S and ${{Z}}\sim {\cal{N}}({{0}},\gamma^2)$ are independent. Herein, symbols ``$\mathop=\limits^d$'' and ${\cal{N}}(\mu,\sigma^2)$ denote, respectively, equality in distribution and family of normal distributions with mean $\mu$ and variance $\sigma^2$. Evidently, for model (\ref{rep-pdf}), we have $Y\vert U \sim {\cal{N}}(\delta,2U\gamma^2)$. Let $\boldsymbol{y}^{\top}=(y_1,y_2,\cdots,y_n)$ be a sample of $n$ independent observations each following a ${\text{K}}$-component S$\alpha$S finite mixture model with PDF
\begin{align}\label{mixture-pdf}
g\bigl({y}_{i}\big \vert {\boldsymbol{\Psi}}\bigr)=\sum_{k=1}^{{\text{K}}}\omega_{k}  f\bigl({y}_{i}\vert \boldsymbol{\theta}_{k}\bigr),
\end{align}
where $\boldsymbol{\omega}^{\top}=(\omega_{1},\cdots,\omega_{{\text{K}}})$ is the vector of mixing proportions such that $\sum_{k=1}^{{\text{K}}}\omega_{k}=1$. We let ${\boldsymbol{\Psi}}=\{\boldsymbol{\omega},\boldsymbol{\theta}_{1},\cdots,\boldsymbol{\theta}_{{\text{K}}}\}$ to be the parameter vector of mixture model (\ref{mixture-pdf}) in which $\boldsymbol{\theta}^{\top}_{k}=(\alpha_{k},\gamma_{k},\delta_{k})$ is the vector of parameters within $k$th component. 
%
The MLE of model (\ref{mixture-pdf}) is obtained directly as
\begin{equation}\label{mle-10}
\hat{\Psi}=\arg\max_{\boldsymbol{\Psi}} \ell(\boldsymbol{\Psi}\vert \boldsymbol{y}),
\end{equation}
where 
\begin{equation}\label{loglike-observed}
\ell(\boldsymbol{\Psi}\vert \boldsymbol{y})=\sum_{i=1}^{n}\log g\bigl({y}_{i}\big \vert {\boldsymbol{\Psi}}\bigr).
\end{equation}
However, rather using (\ref{mle-10}), we prefer to find maximizer $\hat{\Psi}$ (MLE of ${\Psi}$) in (\ref{mle-10}) through the EM algorithm that is more straightforward computationally. To this end, as per (\ref{rep-pdf}) and (\ref{mixture-pdf}), we regard $\boldsymbol{y}$, $\boldsymbol{u}^{\top}=(u_1,u_2,\cdots,u_n)$, and $\boldsymbol{z}^{\top}=(\boldsymbol{z}^{\top}_{1},\cdots,\boldsymbol{z}^{\top}_{n})$ as the vector of observed data, latent variables, and missing variables (labels). Herein, $\boldsymbol{z}_{i}^{\top}=(z_{ik},\cdots, z_{i{\text{K}}})$ defines the component (or label) of the observed value $y_i$, for $i=1,\dots,n$. By convention, the $k$th element of $\boldsymbol{z}_{i}$, that is $z_{ik}$, is one with probability $\omega_{k}$ and the others are zero (for $k=1,\cdots,{\text{K}}$). This means that $\boldsymbol{z}_{i}\sim {\cal{MUL}}\bigl(1,\boldsymbol{\omega}\bigr)$ with PDF given by
\begin{align}\label{gmm-EM-exam-3}
P(\boldsymbol{z}_{i})= \frac{\omega_1^{{z}_{i1}}\times\cdots \times\omega_{\text{K}}^{{z}_{i{\text{K}}}}}{{z}_{i1}!\times\cdots\times {z}_{i\text{K}}!},\qquad z_{ik} \in \{0,1\}, ~ \sum_{k=1}^{{\text{K}}}z_{ik}=1.
\end{align}
The complete data is shown by $\underline{\boldsymbol{x}}=\{\boldsymbol{x}_{1},\cdots,\boldsymbol{x}_{n}\}$ in which $\boldsymbol{x}^{\top}_{i}=(y_{i},u_{i},\boldsymbol{z}^{\top}_{i})$. Such a setting for $\boldsymbol{x}_{i}$ yields a hierarchy given by
\begin{align}\label{symmetric-stable-MCEM-exam-2}
{y}_{i}\big \vert u_{i}, z_{ik}=1 &\sim {\cal{N}}\bigl({\delta}_{k},2 u_{i}\gamma_{k}^{2}\bigr),\nonumber\\
u _{i}\big \vert z_{ik}=1  &\sim {\text{P}}\alpha_{k} {\text{S}},\nonumber\\
\boldsymbol{z}_{i} &\sim P(\boldsymbol{z}_{i}),\quad i=1,\cdots,n.
\end{align}
Therefore, the complete-data log-likelihood is
\begin{align}\label{gmm-EM-exam-7}
\ell_c({\boldsymbol{\Psi}}\vert \underline{\boldsymbol{x}})=&{\text{C}}+\sum_{i=1}^{n}\sum_{k=1}^{{\text{K}}} z_{ik} \log (\omega_{k})+\sum_{i=1}^{n}\sum_{k=1}^{{\text{K}}} z_{ik} \log h(u_{i}\big \vert \alpha_{k}) \nonumber\\
&-\sum_{i=1}^{n}\sum_{k=1}^{{\text{K}}} z_{ik} \Bigl[\log ({\color{blue}{\gamma}}_{k})+\frac{(y_i-\mu_{k})^2 }{2\sigma_{k}^2 u_{i}}\Bigr], 
\end{align} 
where ${\text{C}}$ is a constant independent of ${\boldsymbol{\Psi}}$ and $h(\cdot\vert \alpha_{k})$ is the PDF of P$\alpha_{k}$S distribution. 
For our purposes, we prefer to use a faster version, referred to as the ECME algorithm \cite{liu1994ecme}, rather than the MCEM algorithm that approximates the required posterior expectation(s) within the E-step by the Monte Carlo method, while the ECME algorithm {\color{blue}{computes quickly such posterior expectation(s)}}. Moreover, the ECME algorithm involves the conditionally maximization step (CM) step and CML-step instead of the M-step involved in the ordinary EM algorithm. 
\par In the ECME algorithm framework, within the CM-step, we divide the parameter space into two parts and then find the maximizer of the first part given that the second part is known. Once we find maximizer of the first part in the CM-step, then the maximizer of the second part is found through maximizing the marginal PDF of the observed data within the CML-step. It is proved that ECME is faster than the ordinary EM algorithm \cite{liu1994ecme,mclachlan1997}, however researcher may prefer to apply the ordinary EM algorithm even the ECME analogue is applicable, see \cite{lee2016finite}. At $(t+1)$th iteration, three steps of the ECME algorithm are as follows.
\begin{enumerate}
\item {\bf{E-step}}: Computing $Q\bigl(\boldsymbol{\Psi} \big\vert \boldsymbol{\Psi}^{(t)}\bigr)$, that is expected value of $\ell_c({\boldsymbol{\Psi}}\vert \underline{\boldsymbol{x}})$ with respect to PDF of latent variable $u_{i}$ (and missing label $z_{ik}$) given ${y}_{i}$ and $\boldsymbol{\Psi}^{(t)}$ (for $i=1,\cdots,n$). We have
\begin{align*}
Q\bigl({ \bm \Psi}\big\vert  \bm{ {\Psi}}^{(t)}\bigr)=&E\bigl[\ell_{c}({ \bm \Psi}\vert \underline{\boldsymbol{x}})\big \vert {y}_{i}, \bm {\Psi}^{(t)}\bigr],\nonumber\\
=&{\text{C}}+\sum_{i=1}^{n}\sum_{k=1}^{{\text{K}}} \bigl[\log(\omega_{k})-\log(\gamma_{k}) \bigr]\nonumber\\
&\times E\bigl[z_{ik} \big \vert {y}_{i}, \bm{\Psi}^{(t)}\bigr]\nonumber\\
&+\sum_{i=1}^{n}\sum_{k=1}^{{\text{K}}} E\bigl[z_{ik}\log h\bigl(z_i \big \vert {\alpha}_{k}\bigr)\big \vert {y}_{i}, { \bm \Psi}^{(t)}\bigr]\nonumber\\
&-\sum_{i=1}^{n}\sum_{k=1}^{{\text{K}}}\frac{(y_{i}-\delta_{{\color{blue}{k}}})^2}{2\gamma_{{\color{blue}{k}}}^2} E\bigl[z_{ik} u_{i}^{-1}\big \vert {y}_{i}, { \bm \Psi}^{(t)}\bigr].
\end{align*}
It is not hard to check that 
\begin{align}\label{gmm-EM-exam-8}
\boldsymbol{z}_{i}\big \vert \bigl({y_{i}},\boldsymbol{\Psi}\bigr)\sim {\cal{MUL}}\bigl(1,\boldsymbol{\tau}_{i}\bigr),
\end{align}
where $\boldsymbol{\tau}_{i}^{\top}=(\tau_{i1},\cdots\tau_{i{\text{K}}})$ with

\begin{align} \label{tau}
{\tau}_{ik}=P(z_{ik}=1)=\frac{{\omega}_{k}\times {\color{blue}{f\bigl({y}_{i}\vert \boldsymbol{\theta}_{k}\bigr)}}}{\sum_{k=1}^{{\text{K}}}{\omega}_{k}\times {\color{blue}{f\bigl({y}_{i}\vert \boldsymbol{\theta}_{k}\bigr)}}},
\end{align} 

for $k=1,\cdots,{\text{K}}$ and $i=1,\cdots,n$. This means that
\begin{align} \label{tau0}
E[z_{ik} \big \vert {y}_{i}, \boldsymbol{\Psi}^{(t)}]={\tau}^{(t)}_{ik}.
\end{align} 
Herein, $\tau^{(t)}_{ik}$ is obtained when quantities $\omega^{(t)}_{k}$, $\gamma^{(t)}_{k}$, and $\mu^{(t)}_{k}$ in right-hand side (RHS) of (\ref{tau}) are used in place of parameters $\omega_{k}$, ${\color{blue}{\gamma}}_{k}$, and $\delta_{k}$, respectively. Moreover, it is easy to see that 
\begin{align} \label{Ei0}
E[z_{ik} u_{i}^{-1}\big \vert {y}_{i}, {\bm \Psi}^{(t)}]&={\tau}^{(t)}_{ik}\times E[u_{i}^{-1}\big \vert {y}_{i}, {\bm \Psi}^{(t)}]\nonumber\\
&={\tau}^{(t)}_{ik}\times E^{(t)}_{ik}.
\end{align} 
The posterior expectation $E^{(t)}_{ik}$ can be expressed it in terms of PDF of S$\alpha$S distribution and its first order derivative.
To this end, it turns out from (\ref{rep-pdf}) that
\begin{align}\label{f-rep}
 f\bigl(y_{i}\big \vert \boldsymbol{\theta}_{k}\bigr)=&\int_{0}^{\infty}\frac{u_{i}^{-\frac{1}{2}}}{\sqrt{4\pi}{\color{blue}{\gamma}}_{k}} 
\exp\Big\{-\frac{(y_{i}-\delta_{k})^{2}}{4u_{i}\gamma^{2}_{k}}\Big\} h(u_{i}\big \vert {\alpha}_{k}) du_{i}.
\end{align}
It follows that
\begin{align}\label{ei02}
\frac{\partial \log f\bigl(y_{i}\big \vert \boldsymbol{\theta}_{k}\bigr)}{\partial y_{i}}=&\frac{\partial}{\partial y_{i}} \int_{0}^{\infty}\frac{u_{i}^{-\frac{1}{2}}}{\sqrt{4\pi}\gamma_{k}} 
\exp\Big\{-\frac{(y_{i}-\delta_{k})^{2}}{4u_{i}\gamma^{2}_{k}}\Big\} h(u_{i} \vert {\alpha}_{k}) du_{i} \div f\bigl(y_{i} \vert \boldsymbol{\theta}_{k}\bigr)\nonumber\\
=&\eta_{ik}  \times\int_{0}^{\infty}u_{i}^{-\frac{3}{2}} 
\exp\Big\{-\frac{(y_{i}-\delta_{k})^{2}}{4u_{i}\gamma^{2}_{k}}\Big\}h(u_{i} \vert {\alpha}_{k}) du_{i}\div f\bigl(y_{i} \vert \boldsymbol{\theta}_{k}\bigr)\nonumber\\
=&\eta_{ik}\times E_{ik},
\end{align}
where $\eta_{ik}= -( y_{i}-\delta_{k})/(2\gamma^{2}_{k})$. We have
\begin{align}\label{eik3}
E_{ik}=&\frac{-2\gamma^{2}_{k}}{ y_{i}-\delta_{k}}\times \frac{\partial \log f\bigl(y_{i}\big \vert \boldsymbol{\theta}_{k}\bigr)}{\partial y_{i}}, \qquad y_{i} \neq \delta_{k},
\end{align}
or equivalently
\begin{align}\label{eik}
E^{(t)}_{ik}=&\frac{-2\gamma^{2^{(t)}}_{k}}{ y_{i}-\delta^{(t)}_{k}}\times \frac{\partial \log f\bigl(y_{i}\big \vert \boldsymbol{\theta}^{(t)}_{k}\bigr)}{\partial y_{i}},~ y_{i} \neq \delta^{(t)}_{k}.
\end{align}
Quantity $E[z_{ik} u_{i}^{-1}\big \vert {y}_{i}, \bm {\Psi}^{(t)}]$ is obtained by substituting (\ref{eik}) into RHS of (\ref{Ei0}).
Substituting (\ref{tau0}) and (\ref{Ei0}) into the RHS of $Q\bigl(\bm {\Psi}\big\vert  \bm {\Psi}^{(t)}\bigr)$ obtained in E-step, we have
\begin{align}\label{Q}
Q\bigl({\bm\Psi}\big\vert  {\bm \Psi}^{(t)}\bigr)=&{\text{C}}+\sum_{i=1}^{n}\sum_{k=1}^{{\text{K}}} \tau^{(t)}_{ik} \times \bigl[\log(\omega_{k})-\log(\gamma_{k}) \bigr]\nonumber\\
&+\sum_{i=1}^{n}\sum_{k=1}^{{\text{K}}} \tau^{(t)}_{ik} \times E\bigl[\log h\bigl(z_i \big \vert {\alpha}_{k}\bigr)\big \vert {y}_{i}, {\bm\Psi}^{({{\color{blue}{t}}})}\bigr]\nonumber\\
&-\sum_{i=1}^{n}\sum_{k=1}^{{\text{K}}}\frac{(y_{i}-\delta_k)^2}{2\gamma_k^2} \tau^{(t)}_{ik}\times E^{(t)}_{ik},
\end{align}
{\color{blue}{where $E^{(t)}_{ik}$, given by (\ref{eik}), is evaluated very quickly}}. This completes the E-step.
\item {\bf{CM-step}}: Assuming that $\alpha_{k}$ (for $k=1,\cdots,{{\text{K}}}$) is known. At $(t+1)$th iteration of the ECME algorithm, the CM-step finds maximizer of the first part (that is, $\omega_k, \gamma_{k}$, and $\delta_{k}$) by maximizing RHS of (\ref{Q}) with respect to these parameters. It turns out that
\begin{align}
\frac{\partial{Q}\bigl(\boldsymbol{\Psi}\big\vert \boldsymbol{\Psi}^{(t)}\bigr)}{\partial \omega_{k}}=&\frac{\sum_{i=1}^{n}\tau^{(t)}_{ik}}{\omega_{k}}=0.\label{Q-omega}\\
\frac{\partial{Q}\bigl(\boldsymbol{\Psi}\big\vert \boldsymbol{\Psi}^{(t)}\bigr)}{\partial \delta_{k}}=&\frac{1}{2}\sum_{i=1}^{n}\frac{(y_{i}-\delta_{k})}{\gamma_{k}^{2}}\tau^{(t)}_{ik} E^{(t)}_{ik}=0.\label{Q-delta}\\
\frac{\partial {Q}\bigl(\boldsymbol{\Psi}\big\vert \boldsymbol{\Psi}^{(t)}\bigr)}{\partial \gamma_{k}}=&\sum_{i=1}^{n}\frac{(y_{i}-\delta_{k})^2}{2\gamma_{k}^3}\tau^{(t)}_{ik}{E}^{(t)}_{ik}-\frac{\sum_{i=1}^{n}\tau^{(t)}_{ik}}{\gamma_{k}}=0\label{Q-gamma}.
\end{align}
Hence, the updated parameters $\omega^{(t+1)}_k$ and $\delta^{(t+1)}_{k}$ are
\begin{align}
\omega_{k}^{(t+1)}=&\frac{\sum_{i=1}^{n}{\tau}^{(t)}_{ik}}{n}\label{omega}\quad {\text{{\color{blue}{(using the Lagrange multiplier),}}}}\\
{\delta}^{(t+1)}_{k}=&\frac{\sum_{i=1}^{n}y_{i}\tau^{(t)}_{ik}{E}^{(t)}_{ik}}{\sum_{i=1}^{n}\tau^{(t)}_{ik}{E}^{(t)}_{ik}}\label{delta}.
\end{align}
The CM-step is complete by finding $\gamma_{k}^{(t+1)}$ as follows.
\begin{align}\label{gamma}
\bigl[\gamma_{k}^{(t+1)}\bigr]^2=&\frac{\sum_{i=1}^{n}\bigl[y_{i}-\delta_{k}^{(t+1)}\bigr]^2 \tau^{(t)}_{ik}{E}^{(t)}_{ik}}{2 \sum_{i=1}^{n}\tau^{(t)}_{ik}}.
\end{align}
\item {\bf{CML-step}}:
The tail thickness parameter can be updated by maximizing the marginal log-likelihood $\ell(\boldsymbol{\Psi}\vert \boldsymbol{y})$ given in (\ref{loglike-observed}), see \citep{basso2010robust,cabral2012}. Therefore
\begin{equation}\label{mle-2}
\boldsymbol{\alpha}^{(t+1)}=\arg\max_{\boldsymbol{\alpha}}\sum_{i=1}^{n}\log \sum_{k=1}^{{{{\text{K}}}}}\omega^{(t+1)}_{k} f\bigl({y}_{i}\big \vert {\boldsymbol{\theta}^{(t+1)}_{-\alpha_{k}}}\bigr).
\end{equation}
where ${\boldsymbol{\theta}^{(t+1)}_{-\alpha_{k}}}=\bigl(\alpha_{k},\gamma^{(t+1)}_{k},\delta^{(t+1)}_{k}\bigr)$, for $k=1,\cdots,{{\text{K}}}$. This completes the CML-step.
\end{enumerate}
Using starting values $\bm \omega^{(0)}, \bm \alpha^{(0)},\bm \gamma^{(0)}$, $\bm \delta^{(0)}$, and iterating alternatively the E-, CM-, and CML-steps described above, then the MLE of $\boldsymbol{\Psi}$, denoted by $\hat{\boldsymbol{\Psi}}$, is obtained.
\section{Discussion}\label{diss}
Herein, we discuss some critical aspects when implementing the ECME algorithm. These include how to: compute the PDF of S$\alpha$S distribution, determine the starting values, determine the stopping criterion for the ECME algorithm, compute the standard error (SE), and check the robustness of the ECME algorithm when size sample size is small. 
\subsubsection{Computing PDF of S$\alpha$S distribution}
As it seen, computing the PDF of S$\alpha$S distribution plays an important role for implementing all three steps of the ECME algorithm proposed in Section \ref{mle}. There are numerical issues when computing the PDF of an $\alpha$-stable distribution, see \cite{nolan1997numerical}. In general, for computing the PDF of $\alpha$-stable distribution, one can use Theorem 1 and Theorem 2 of \cite{nolan1997numerical}. Based on formula given in Theorem 2, the PDF of each S$\alpha$S distribution is obtained by applying the inversion formula on (\ref{chf}). This yields  
\begin{equation}\label{sas-pdf2}
f(y\vert\boldsymbol{\theta})=\frac{1}{\pi\gamma}\int_{0}^{\infty}\exp\bigl\{-t^\alpha\bigr\} \cos\bigl(\frac{y-\delta}{\gamma}t\bigr)dt.
\end{equation}
As pointed out by \cite{nolan1997numerical}, there are some numerical issues for computing (\ref{sas-pdf2}) when: 1)- $\alpha<1$ and 2)- quantity $\vert y-\delta\vert/\gamma$ is large. In the first case, the range of integration becomes large and in the second case, the integrand in (\ref{sas-pdf2}) oscillates quickly infinite number of times. In both cases, precise evaluation of $f(y\vert\boldsymbol{\theta})$ through the known numerical methods is difficult. Fortunately, two asymptotic series developed for the $\alpha$-stable distribution that are quite efficient when both of above issues arise and hence, we use these asymptotic series for computing efficient evaluation of $f(y\vert\boldsymbol{\theta})$ \cite{teimouri2008anovel} when these series are convergent. If quantity $\vert y-\delta\vert/\gamma$ falls outside the convergence region of these series, then we compute the PDF of S$\alpha$S distribution using Theorem 1 of \cite[pp. 761]{nolan1997numerical} by applying a 50-point Gauss-Legendre quadrature rule \citep{dahlquist2003numerical} on formula 
\begin{eqnarray}\label{sas-pdf1}
\displaystyle
 \ f\bigl(y\big \vert \bm \theta^{\top}=(\alpha,1,0)\bigr)=\left\{\begin{array}{r}
\frac{\alpha y^{\frac{1}{\alpha-1}}}{\pi\vert \alpha -1\vert}
\int_{0}^{\frac{\pi}{2}}q(t,\alpha)\times \exp\Bigl\{-y^{\frac{\alpha}{\alpha-1}}q(t,\alpha)\Bigr\} dt,~ \mathrm{{if}}\ \alpha \ne 1,
\\
\frac{1}{\pi(1+y^2)},~~~~~~~~~~~~~~~~~~~~~~~~~~~~~~~~~~~~~~~~~~~~ \mathrm{if}\ \alpha= 1,
\end{array} \right.
\end{eqnarray}
where 
\begin{equation*}
q(t,\alpha)=\Bigl[\frac{\cos(t)}{\sin(\alpha t)}\Bigr]^{\frac{\alpha}{\alpha-1}}\times\frac{\cos[(\alpha-1)t]}{\cos(t)}.
\end{equation*}
We note that formula (\ref{sas-pdf1}) provides the PDF of S$\alpha$S distribution in standard ($\gamma=1$ and $\delta=0$) case. Our investigations show that the accuracy of this approach is almost  single-precision and on the average computes the PDF of S$\alpha$S distribution as fast as the package STABLE that is coded in C++.   
\subsubsection{Starting values} 
In order to determine the true number of components, we use the Akaike information criterion (AIC) \citep{akaike1974new} defined as:
\begin{equation}\label{aic}
{\text{AIC}}=2M-2 \ell(\hat{\boldsymbol{\Psi}}\vert \boldsymbol{y}),
\end{equation}
where $M$ denotes the length of maximizer $\hat{\boldsymbol{\Psi}}$ or number of unknown parameters within model (\ref{mixture-pdf}) and $\ell(\boldsymbol{\Psi}\vert \boldsymbol{y})$ is given by (\ref{loglike-observed}). The value of ${\text{K}}\in{\mathbb{N}}$ that yields smallest AIC is chosen as the true number of components. Once ${\text{K}}$ is known, the set of observed data $\boldsymbol{y}$, is partitioned into ${\text{K}}$ initial clusters using the well-known k-means \citep{hartigan1979algorithm} clustering approach. 
The starting values for the ECME algorithm are obtained as follows. The median and proportion of initial clusters are considered as $\delta^{(0)}_{k}$ and $\omega^{(0)}_{k}$, respectively, for $k=1,\cdots,{\text{K}}$. The starting values $\alpha^{(0)}_{k}$ and $\gamma^{(0)}_{k}$ are obtained by applying the log-moment approach \citep{kuruoglu2001density} on absolute value of shifted data, that is $\vert \boldsymbol{y}_{k}- \delta^{(0)}_{k}\vert$ in which $\boldsymbol{y}_{k}$ denotes the set of observed data within the $k$th initial cluster.
\subsubsection{Stopping criterion}
There are different rules for stopping the EM algorithm, see \citep{mclachlan1997,dias2004empirical}. Suppose we are in $(t+1)$th iteration of the ECME algorithm. We terminate the algorithm if the relative log-likelihood \begin{equation}\label{rll}
RLL=\Big \lvert 
\frac{\ell(\boldsymbol{\Psi}^{(t+1)}\vert \boldsymbol{y})}{\ell(\boldsymbol{\Psi}^{(t)}\vert \boldsymbol{y})}-1 \Bigr\rvert,
\end{equation}
 is less than some given threshold $\epsilon$. This type of termination rule has been used in \cite{basso2010robust,cabral2012} for stopping the ECME algorithm. In this work we set $\epsilon=10^{-5}$ if size of sample within each component is small ($3 \leq n\leq 20$), otherwise $\epsilon=10^{-6}$.
\subsubsection{Standard error}\label{se}
Under the regularity conditions given in \citep{zacks1971theory}, the expected Fisher information matrix of model  (\ref{mixture-pdf}) is given by
\begin{align}
\label{FI0}
\displaystyle
{\cal{\bf I}}({\bm \Psi})=-E\left( \frac {\partial^2 \ell({\bm \Psi}\vert {\bf y})}{\partial {\bm \Psi} \partial{\bm \Psi}^{\top}}\right).
\end{align}
As usual, the covariance matrix of maximizer $\widehat{\bm \Psi}$
is approximated by ${\cal{\bf I}}^{-1}(\widehat{\bm \Psi})$. But,  for a finite mixture model, computing the RHS of (\ref{FI0}) is computationally intensive and hence, we would rather prefer to approximate the covariance matrix of $\widehat{\bm \Psi}$ by the observed Fisher information (OFI) matrix. To this end, we employ the method proposed in \cite{basford1997standard} that computes OFI as 
\begin{align*}
\displaystyle
\sum_{i =1}^{n} \widehat{\bf s}_{i} \widehat{\bf s}^{\top}_{i},
\end{align*}
where
\begin{align}\label{hi}
\widehat{\bf s}_{i} =& \frac {\partial \ell({\bm \Psi}\vert {\bf y})}{\partial {\bm \Psi}}
\bigg \vert_{{\bm \Psi} = \widehat{\bm \Psi}}.
\end{align}
Details for computing (\ref{hi}) are given in Appendix \ref{app1}.
\subsubsection{Small sample size}
In some applications such as signal processing the sample size can be small, see \citep[pp. 17, last paragraph]{nolan2003stable}. In such a case, the optimization routines developed for finding maximum (minimum) of log-likelihood (minus of log-likelihood) may get stuck in a local minimum because of poor starting values for parameters and hence the EM algorithm fails to find the MLE. In this work, when sample size is small ($3\leq n \leq 20$, say), then the maximizer of parameter $\alpha$ obtained during the CML-step is likely to be unreliable specially when $\alpha$ is small since the extremes get more likely. The argument below shows that if maximizer ${\alpha}^{(t+1)}$ is small, then maximizer ${\gamma}^{(t+1)}$ is influenced by a few large extreme values regardless of the fact whether or not the true value of $\alpha$ is small. We start with quantity $E_{ik}$ in (\ref{Ei0}). Direct computations show that this quantity can be represented as 
\begin{align}\label{Ei-direct}
E_{ik}=E[u_{i}^{-1}\big \vert {y}_{i}, {\bm \Psi}]=\frac{
\int_{0}^{\infty}\frac{u_{i}^{-\frac{3}{2}}}{\sqrt{4\pi}\gamma_{k}} 
\exp\Big\{-\frac{(y_{i}-\delta_{k})^{2}}{4u_{i}\gamma^{2}_{k}}\Big\} h(u_{i}\big \vert {\alpha}_{k}) du_{i}}{
\int_{0}^{\infty}\frac{u_{i}^{-\frac{1}{2}}}{\sqrt{4\pi}\gamma_{k}} 
\exp\Big\{-\frac{(y_{i}-\delta_{k})^{2}}{4u_{i}\gamma^{2}_{k}}\Big\} h(u_{i}\big \vert {\alpha}_{k}) du_{i}}.
\end{align}
If $\vert y_{i}-\delta_{k}\vert \rightarrow 0$, then we can see that
\begin{align}\label{eik-alpha0}
E_{ik}\approx\frac{
\int_{0}^{\infty}\frac{u_{i}^{-\frac{3}{2}}}{\sqrt{4\pi}\gamma_{k}} 
 h(u_{i}\big \vert {\alpha}_{k}) du_{i}}{
\int_{0}^{\infty}\frac{u_{i}^{-\frac{1}{2}}}{\sqrt{4\pi}\gamma_{k}} 
 h(u_{i}\big \vert {\alpha}_{k}) du_{i}},
\end{align}
that is ratio of moments of orders -3/2 and -1/2 of P$\alpha$S distribution. It follows from \cite[pp. 3]{devroye2009random} that
\begin{align}\label{eik-alpha}
E_{ik}\approx \frac{E(U^{-\frac{3}{2}})}{E(U^{-\frac{1}{2}})}=2\frac{\Gamma(\frac{3}{\alpha})}{\Gamma(\frac{1}{\alpha})}.
\end{align}
Obviously, when ${\alpha}$ is small (e.g. ${\alpha}<0.2$) then RHS of (\ref{eik-alpha}) becomes large. Moreover, we note that if $\vert y_{i}-\delta_{k}\vert$ is large, then $E_{ik} \rightarrow 0$. The large value of $E_{ik}$ has no effect directly on maximizer ${\delta}^{(t+1)}_{k}$ in (\ref{delta}) since terms $E_{ik}$ in numerator and denominator of (\ref{delta}) are expected to cancel each other out. But, as it is seen from (\ref{gamma}), ${\delta}^{(t+1)}_{k}$ is influenced directly by $E_{ik}$. Therefore, when sample size is small, all three estimators of $\alpha$, $\gamma$, and $\delta$ are significantly biased. To avoid this issue, we use the method proposed in \cite{teimouri2018algorithm} that is summarized in Algorithm \ref{alg1} given below. Our investigations reveal if sample size is small, then following Algorithm \ref{alg1}, rather than the CML-step, significantly lessened the bias of all three  estimators of $\alpha$, $\gamma$, and $\delta$ proposed by the ECME algorithm. Herein, for saving space, we just give the corresponding algorithm for implementing this method and refer the reader to \cite{teimouri2018algorithm} for more detailed information. It is worth to note that, within Algorithm \ref{alg1}, the PDF of normal distribution with mean $\mu$ and standard deviation $\sigma$ at $y$ is shown by ${\cal{N}}(y,\mu,\sigma^2)$.
\section{Simulation study and model validation}\label{sim}
\pagenumbering{gobble}

\vspace{5mm}
\begin{algorithm}
\caption{Updating tail index within the CML-step when sample size is small.}
 \label{alg1}
\begin{algorithmic}[1]
\State Read integer value $J$ (e.g. $J=20$), observed data $\boldsymbol{y}^{\top}=(y_{1},\cdots,y_{n})$, and define $\boldsymbol{a}$ as a vector of zeros of length $J$; 
\State At $(t+1)$ iteration of the ECME algorithm, within the CML-step, read $\alpha^{(t)}_{k}$, $\gamma^{(t+1)}_{k}$, and $\delta^{(t+1)}_{k}$;
\State Set $j=1$; 
\While{$j \leq J$}  
\State Set $i=1$ and let $\boldsymbol{z}$ to be a vector of zeros of length $n$;
\While{$i \leq n$}  
\State Generate $w$ from Weibull distribution with shape parameter $\alpha^{(t)}$;
\State Set $C=\exp\bigl\{ \frac{-0.5}{\sqrt{2\pi} \vert y_i\vert} \bigr\}$;
\State Generate $u$ from uniform distribution on $(0,1)$;
\If{ $C\times u < {\cal{N}}\bigl(y_i,0,2\frac{\gamma^{(t+1)}_{k}}{w^2}\bigr)$ }
\State $z_i \leftarrow w$ and $i\leftarrow i + 1$; 
\EndIf
\EndWhile 
\State Find maximizer $a_{j}$ as 
\begin{align*}
a_{j}=\arg\max_{0<x<2} \Bigl\{-n\log(x)	-(x - 1)\sum_{i=1}^{n}\log(z_i) + \sum_{i=1}^{n} z_i^x\Bigr\}; 
\end{align*}
\State $j\leftarrow j + 1$;
\EndWhile  
\State Accept $\alpha_{k}^{(t+1)}=J^{-1}\times \sum_{j=1}^{J}a_{j}$;
\State {\bf{end}}
\end{algorithmic}
\end{algorithm}
\subsubsection{Simulated and real data structure}
Performance of the proposed ECME algorithm is shown in this subsection by fitting the finite mixture of S$\alpha$S distributions to the simulated and one set of real data. First, in order to demonstrate performance of the ECME algorithm in the case of small sample size, we simulate $N=2000$ samples of size $n=10$ from standard S$\alpha$S distribution for $\alpha=\{0.4,0.6,\cdots,1.8\}$. The bias and the root mean square error (RMSE) of all $N=2000$ estimators are obtained based on four approaches including: the characteristic function (CF) \citep{kogon1998characteristic}, the sample quantile (QU) \citep{mcculloch1986simple}, the maximum likelihood (ML) \citep{nolan2001maximum}, and the ECME algorithm proposed in this work (denoted by EM). By definition, for a sequence of estimators $\{\hat{\lambda},\cdots,\hat{\lambda}_{L}\}$ of unknown parameter $\lambda$, the Bias and RMSE criteria are obtained as follows.
\begin{align*}
{\text{Bias}}&=L^{-1}\sum_{l=1}^{L}\bigl(\hat{\lambda}_{l}-\lambda\bigr),\\
\bigl[{\text{RMSE}}\bigr]^{2}&=(L-1)^{-1}\sum_{l=1}^{L}\bigl(\hat{\lambda}_{l}-\lambda\bigr)^2.
\end{align*}
\par Second, we simulate $N=200$ samples of size {\color{blue}{$n=300$}} realizations generated from a three-component S$\alpha$S mixture model with parameters under two scenarios. The first scenario assumes that: $\boldsymbol{\omega}^{\top}=(1/3,1/3,1/3)$, $\boldsymbol{\alpha}^{\top}=(1,1,1)$, $\boldsymbol{\gamma}^{\top}=(1,1,1)$, and $\boldsymbol{\delta}^{\top}=(-5,0,5)$ that is in fact a three-component Cauchy mixture distribution. Under the second scenario, we let $\boldsymbol{\omega}^{\top}=(1/3,1/3,1/3)$, $\boldsymbol{\alpha}^{\top}=(1.5,1.5,1.5)$, $\boldsymbol{\gamma}^{\top}=(0.5,0.5,0.5)$, and $\boldsymbol{\delta}^{\top}=(-15,0,15)$. For comparison purposes, the CPU usage time (execution time), the Adjusted Rand index (ARI) \citep{hubert1985comparing}, and AIC are computed when three-component S$\alpha$S and three-component Student's $t$ mixture models are fitted to the simulated data in all $N=200$ runs. For fitting S$\alpha$S and Student's $t$ mixture models we apply the proposed ECME algorithm and R package \verb+mixsmsn+ \citep{prates2013mixsmsn}, respectively. These two models are denoted in Figure \ref{fig2} by S$\alpha$S and Student's $t$, respectively.
\par Finally, in the third part, we investigate performance of the proposed ECME algorithm for fitting a two-component S$\alpha$S mixture model to a set of real data while two-component mixtures of skewed Student's $t$ and Student's $t$ are considered as competitors. 
\subsubsection{Results}
\par
\begin{figure*}
\centering{}
\includegraphics[width=70mm, height=60mm]{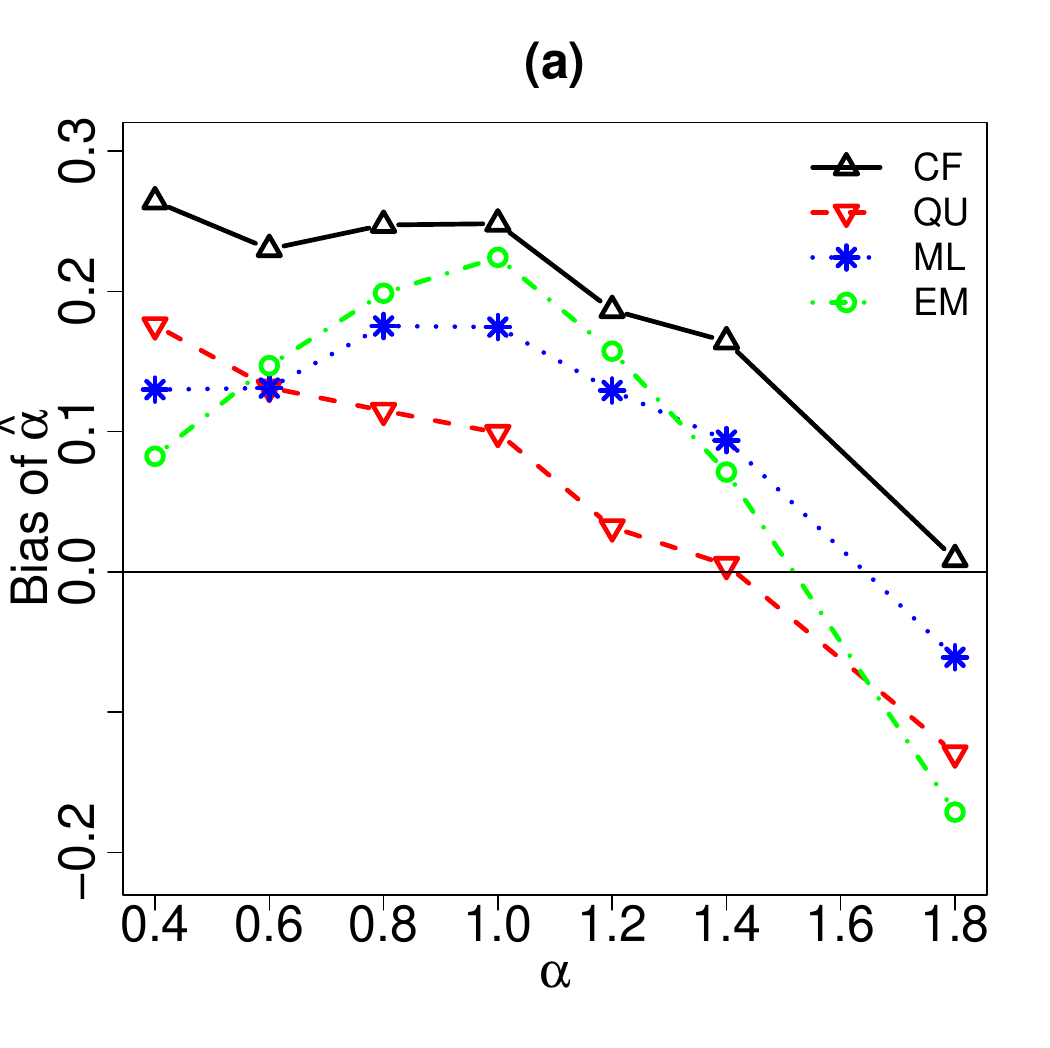}
\includegraphics[width=70mm, height=60mm]{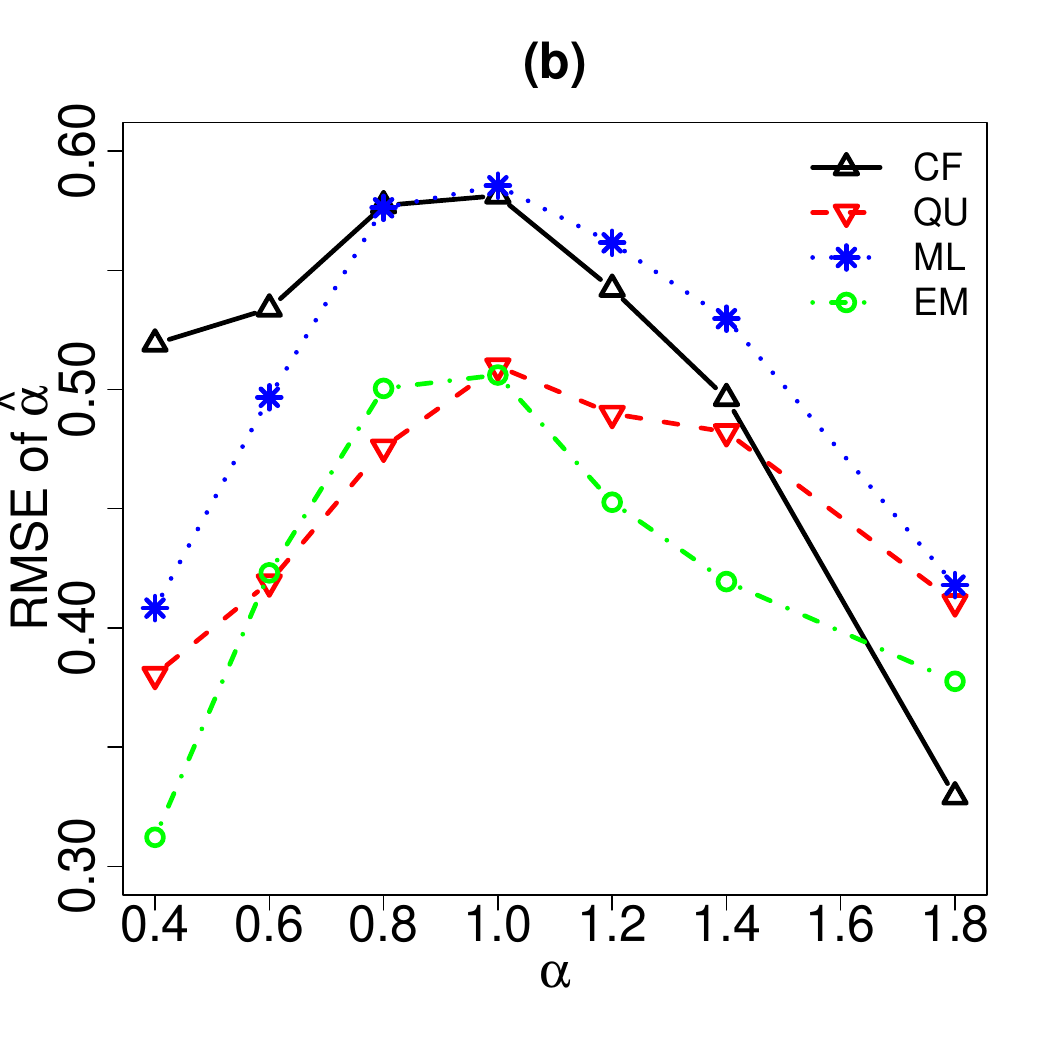}\\
\includegraphics[width=70mm, height=60mm]{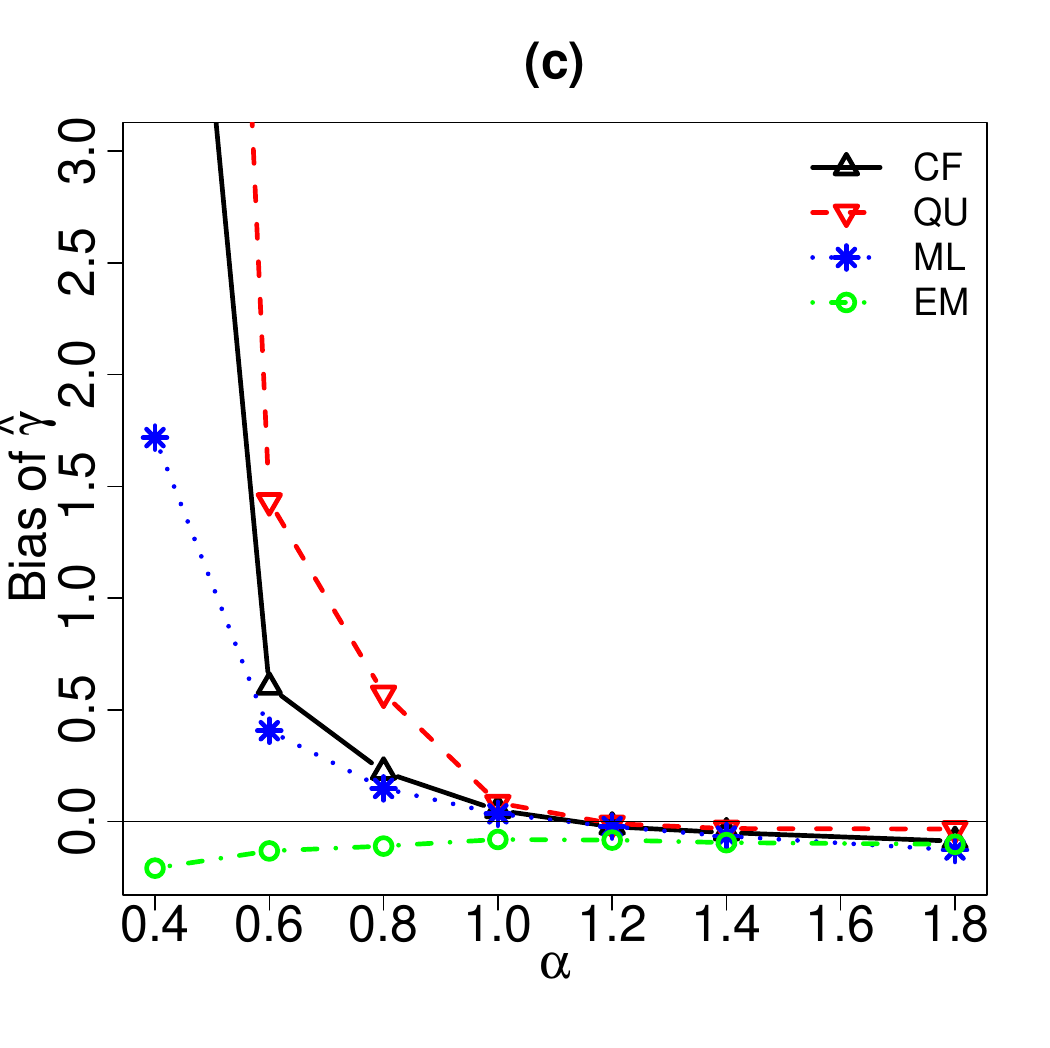}
\includegraphics[width=70mm, height=60mm]{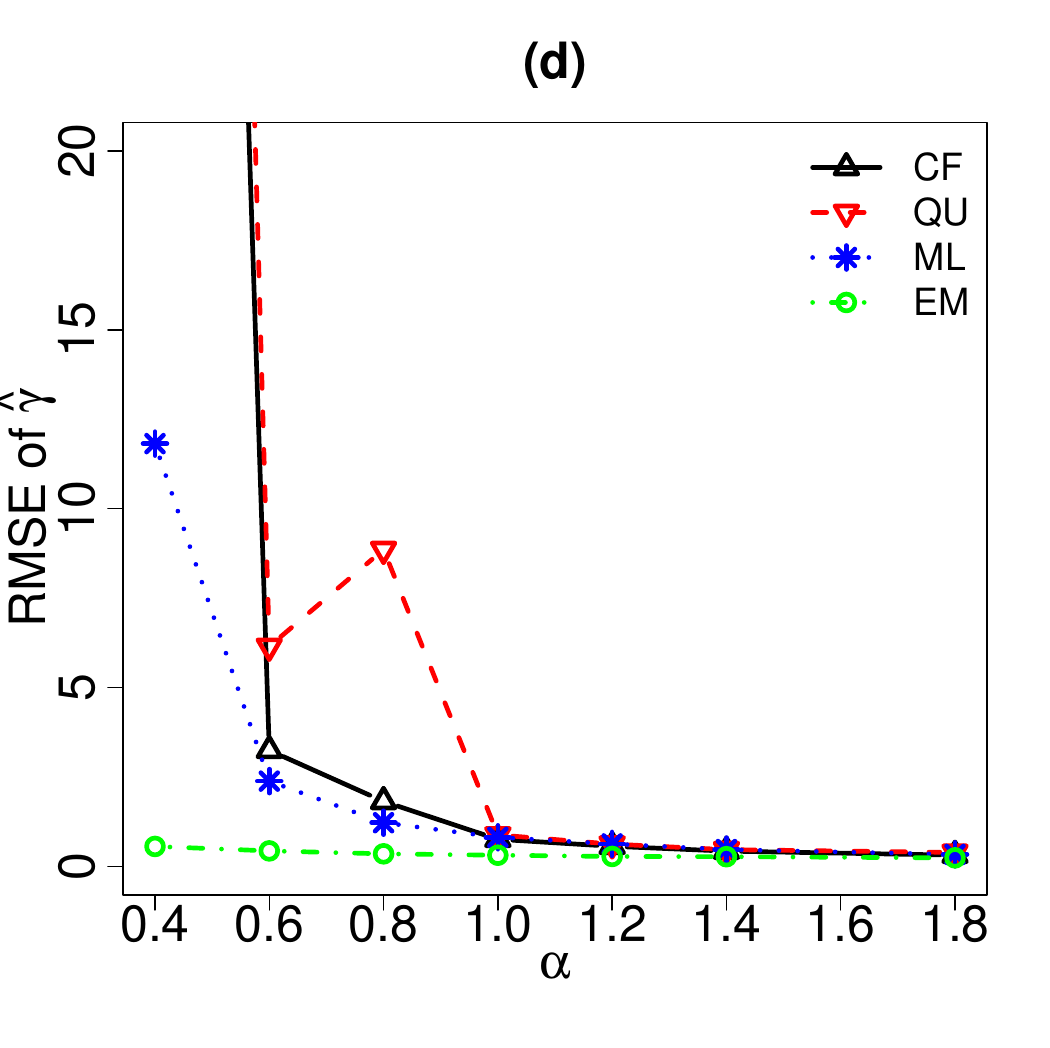}\\
\includegraphics[width=70mm, height=60mm]{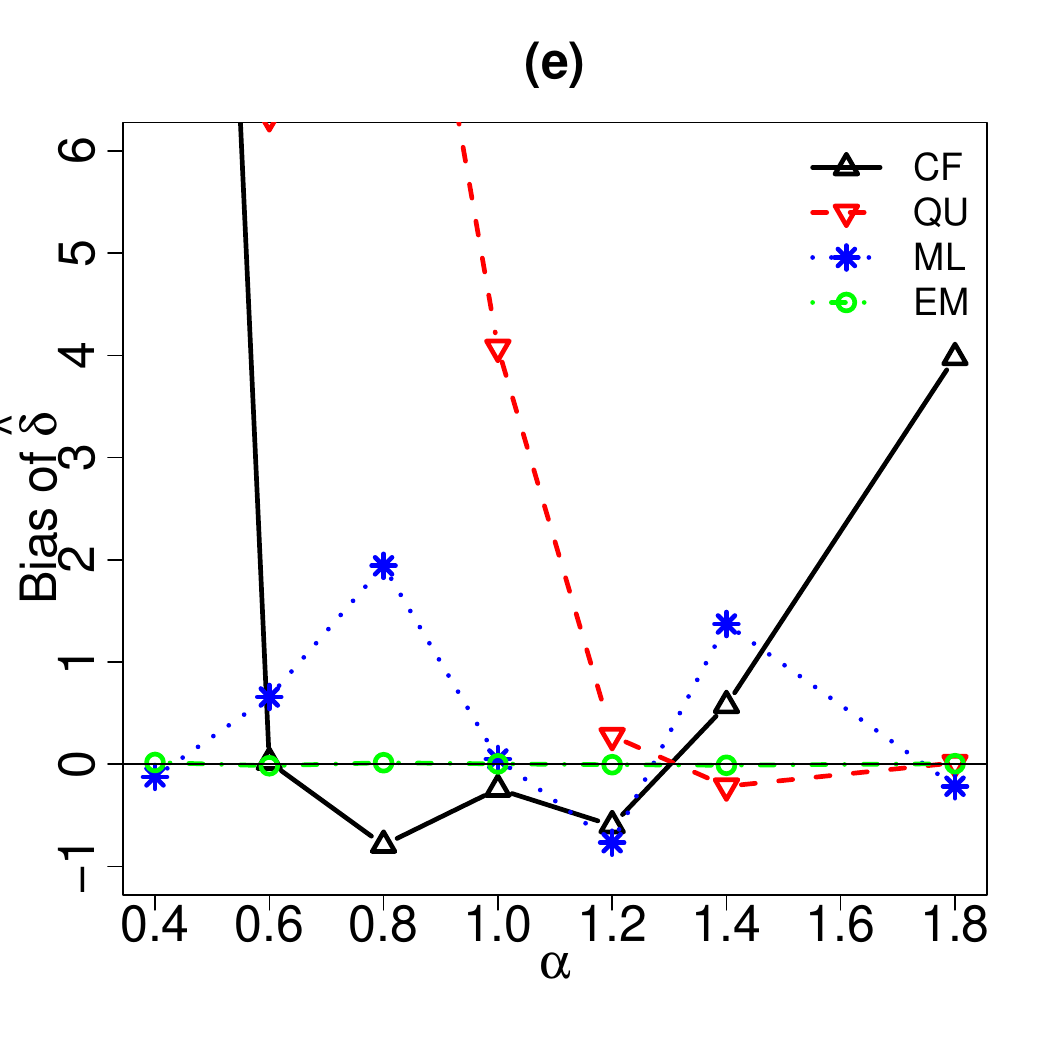}
\includegraphics[width=70mm, height=60mm]{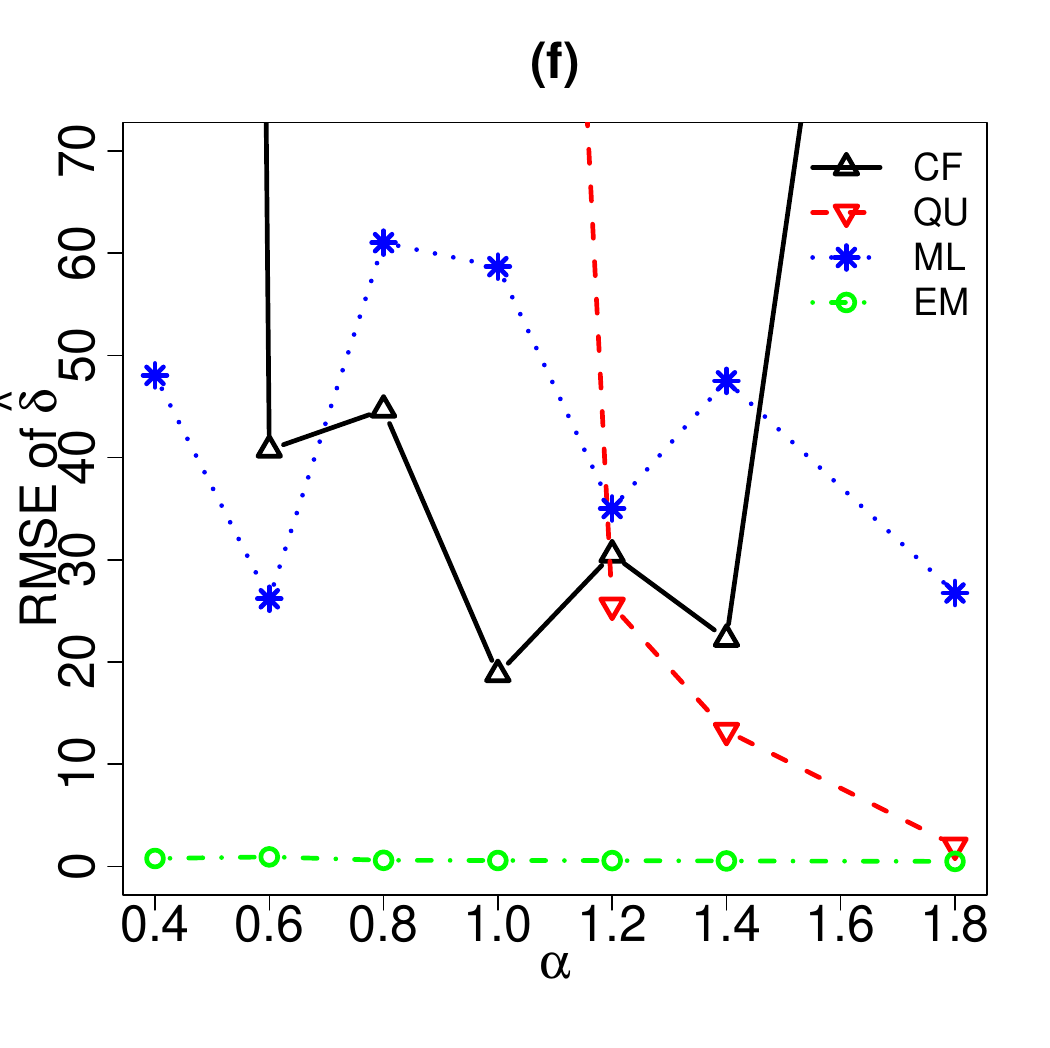}
\caption{Bias and RMSE of $\hat{\alpha}$, $\hat{\gamma}$, and $\hat{\delta}$ for small sample size.}
\label{fig1}
\end{figure*}

 As it is seen from Fig. \ref{fig1}, for small sample size, the RMSE of the proposed ECME algorithm is less than that for all other three competitors when estimating $\delta$ and $\gamma$. Moreover, this algorithm establishes superior estimator for $\alpha$ over all other candidates except for method CF (when $\alpha > 1.6$, subfigure (b)) and method QU (when $0.6 \leq \alpha \leq 1$, subfigure (b)). As per Figure \ref{fig1}, the estimator of $\alpha$ proposed by ECME algorithm shows smaller bias than: estimator of $\alpha$ [for $\alpha \leq 0.6$, subfigure (a)], estimator of $\gamma$  [for $\alpha \leq 0.8$, subfigure (c)], and estimator of $\delta$ [for $\alpha \geq 0.2$, subfigure (e)] provided by other approaches. 
\par
\begin{figure*}
\centering{}
\includegraphics[width=70mm, height=60mm]{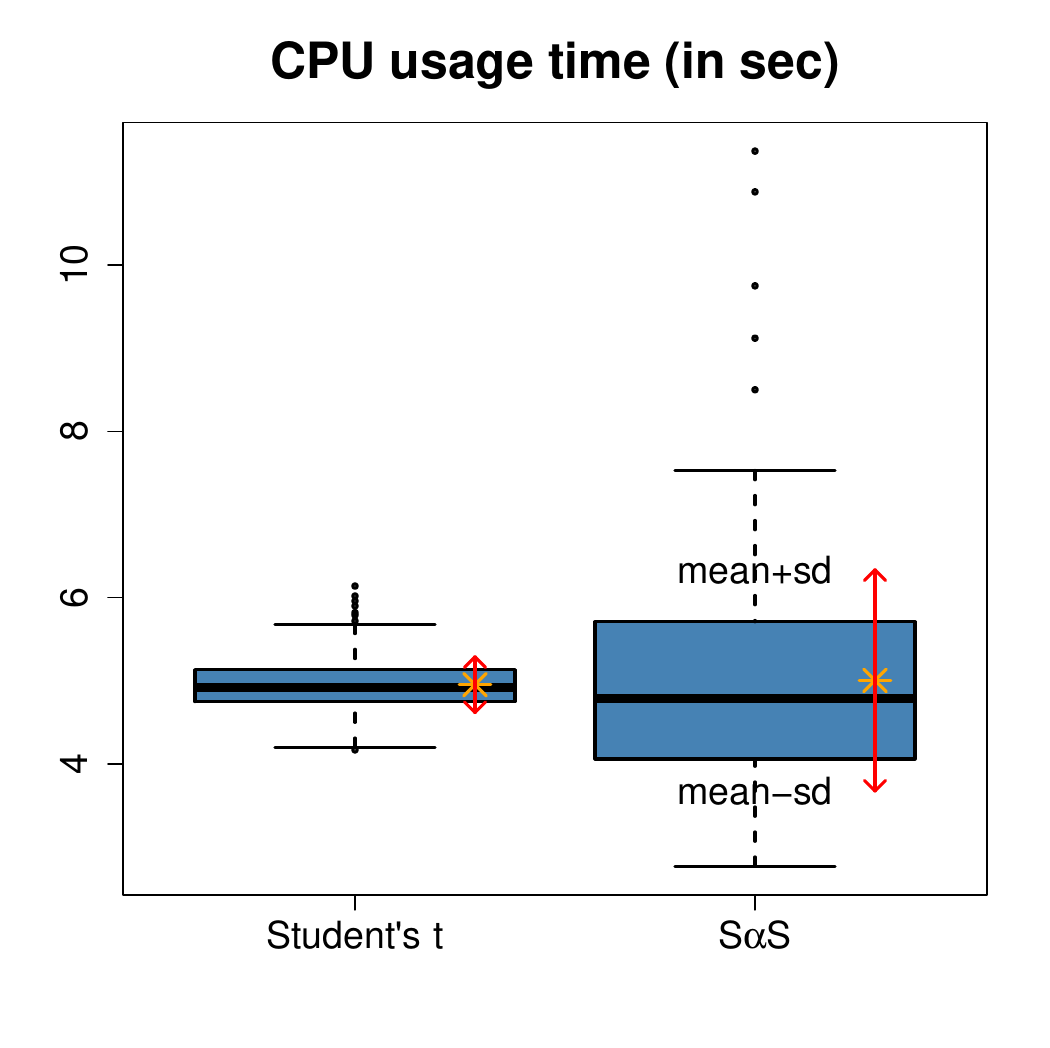}
\includegraphics[width=70mm, height=60mm]{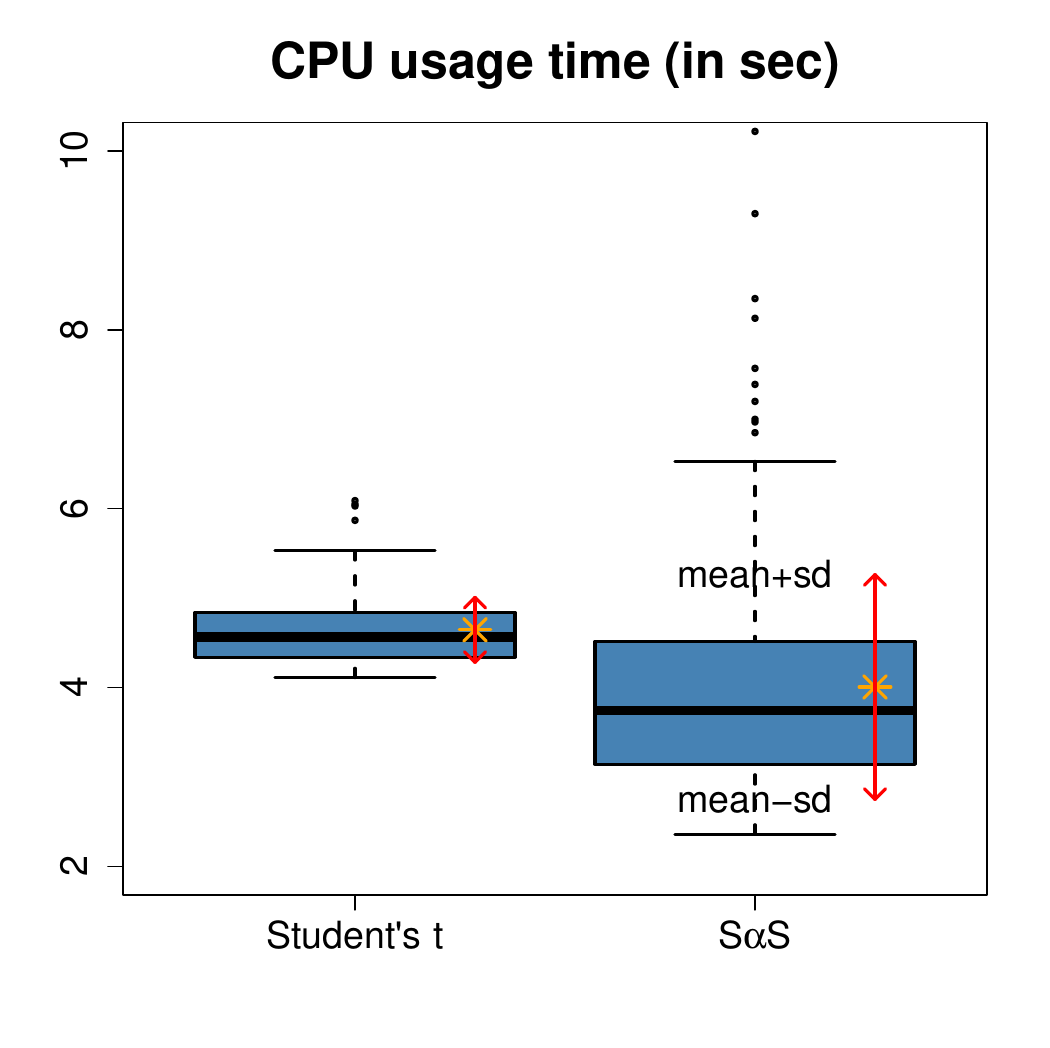}\\
\includegraphics[width=70mm, height=60mm]{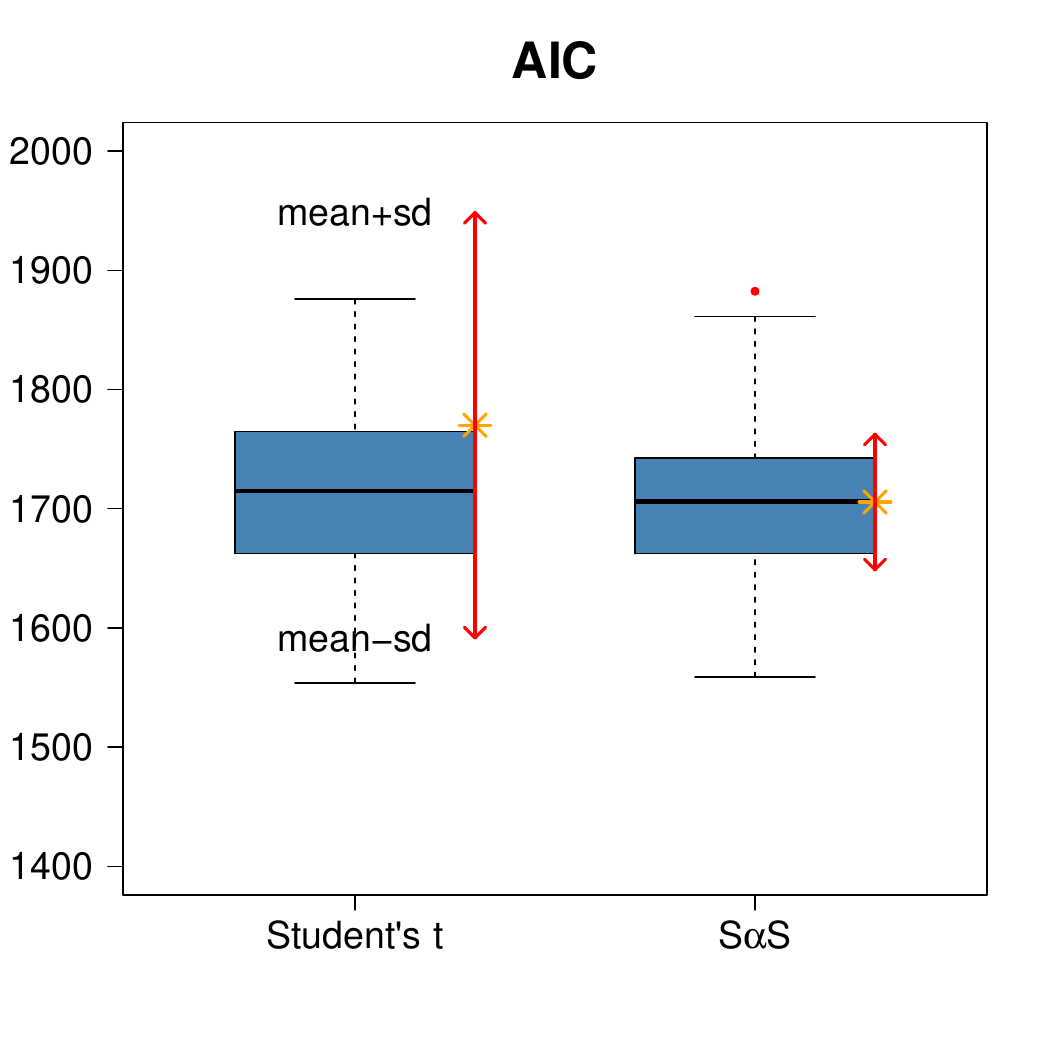}
\includegraphics[width=70mm, height=60mm]{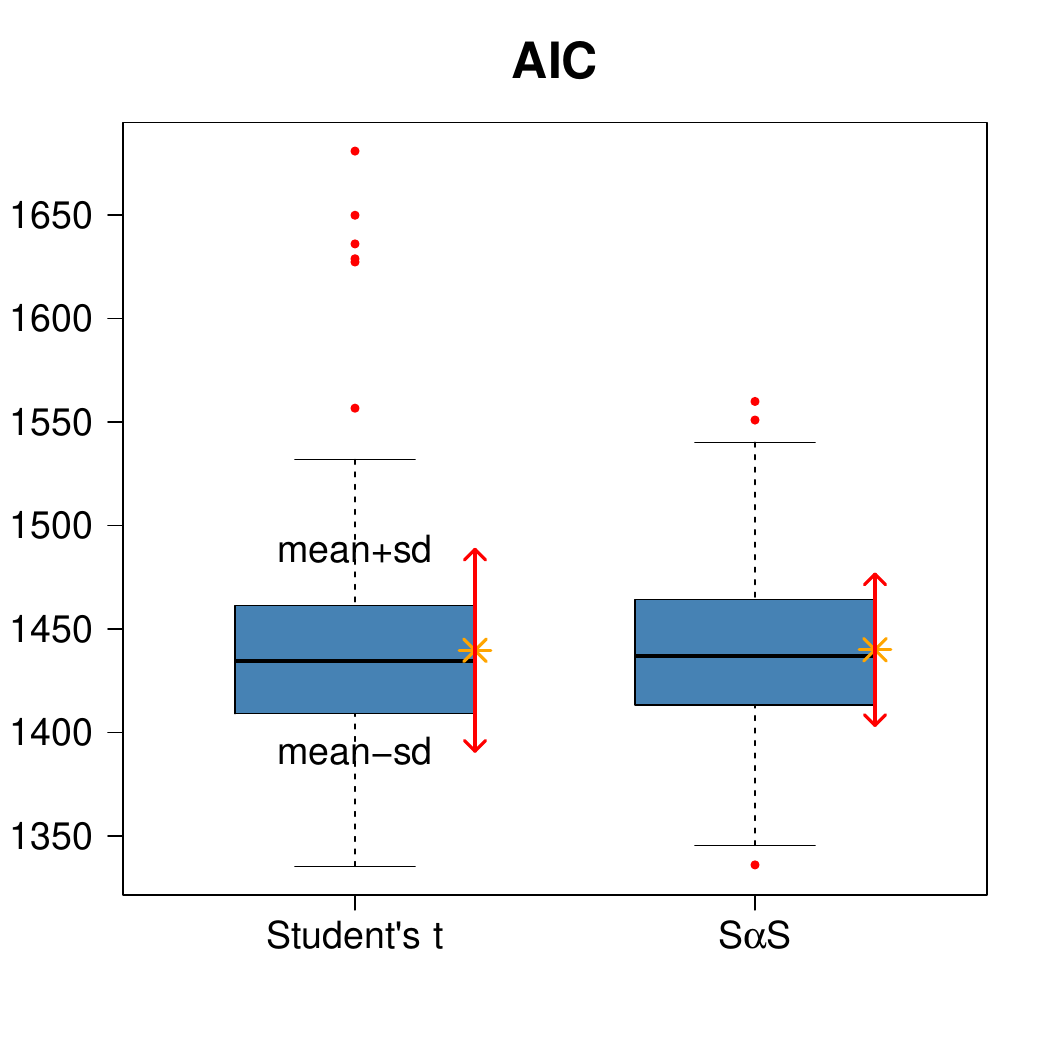}\\
\includegraphics[width=70mm, height=60mm]{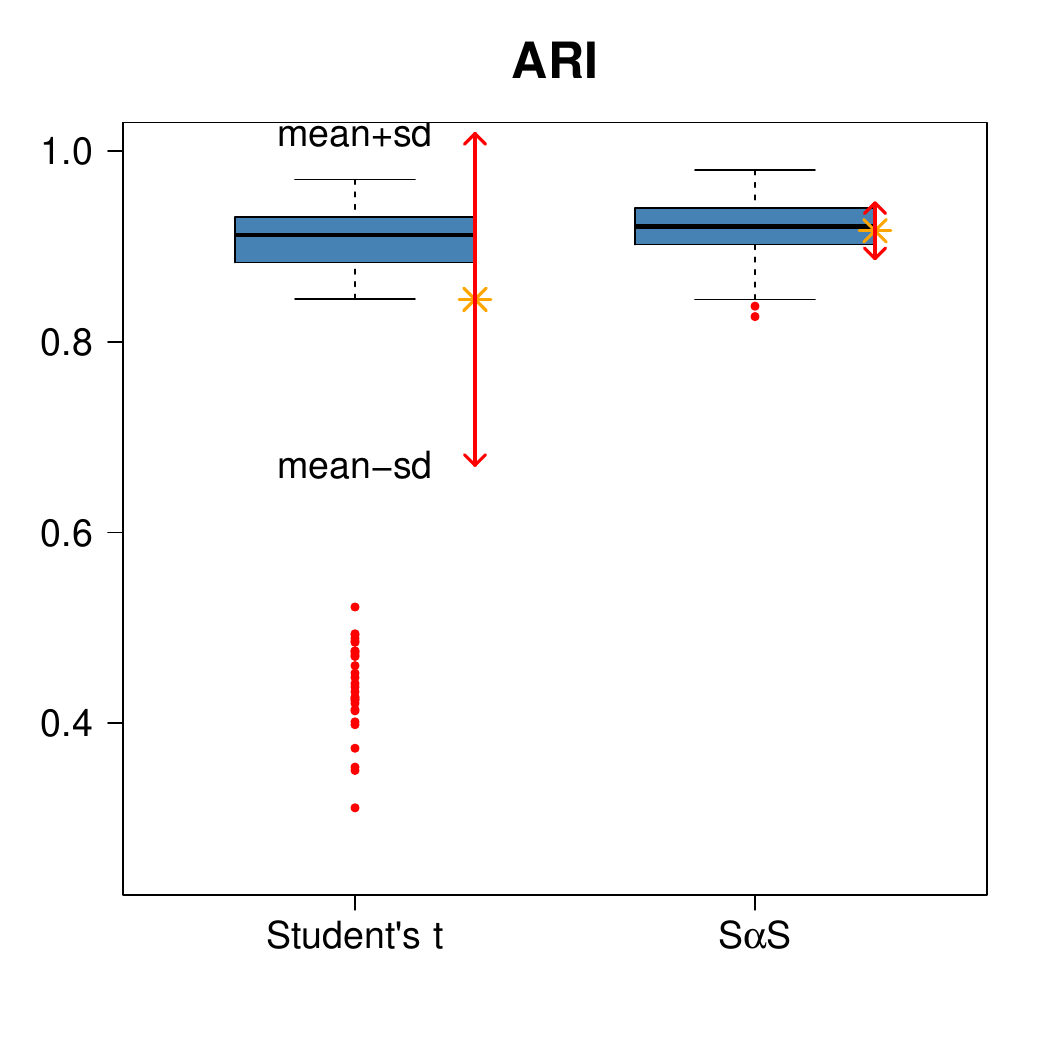}
\includegraphics[width=70mm, height=60mm]{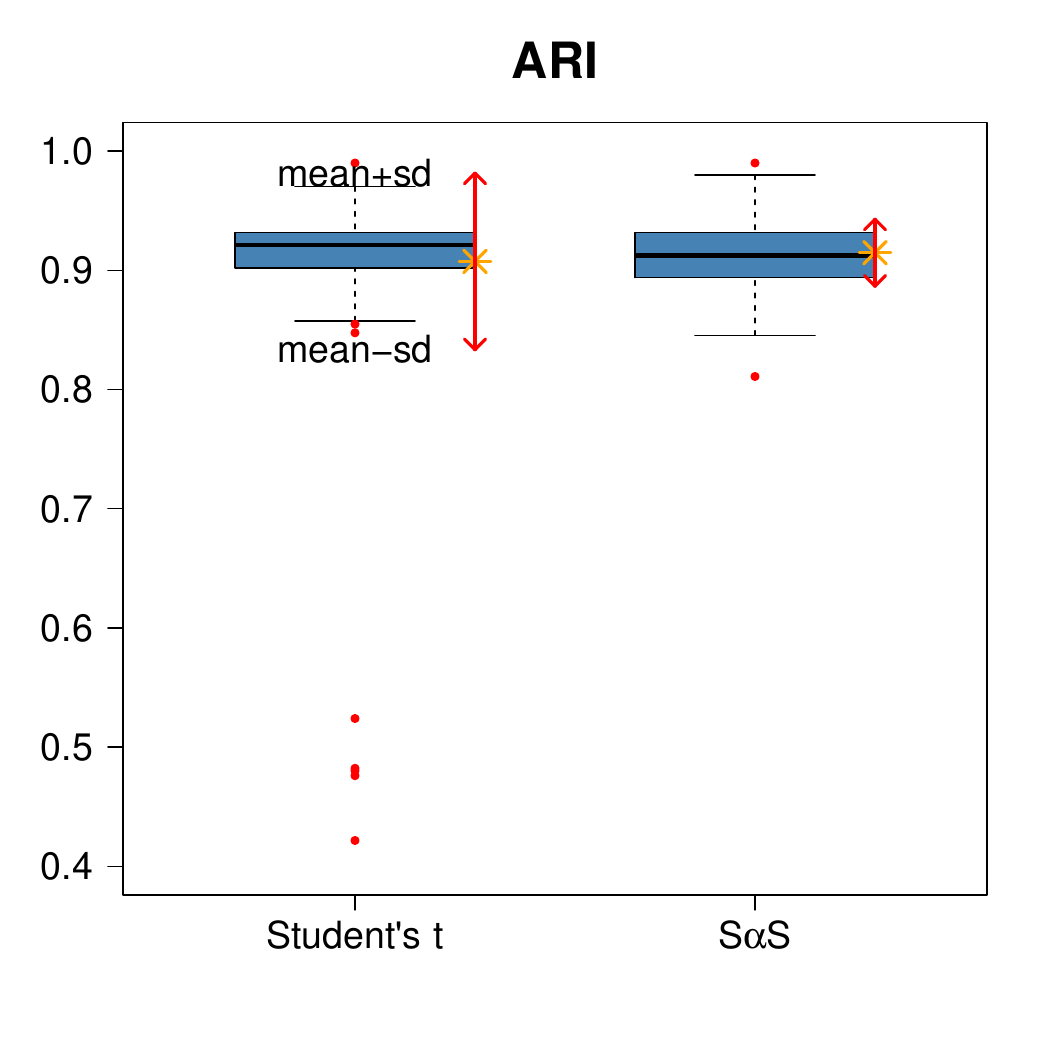}\\
\caption{CPU usage time, AIC, and ARI for implementing three-component Student's $t$ and S$\alpha$S mixture models fitted to a sample of 300 realizations simulated from S$\alpha$S mixture model (subfigures in first and second columns correspond to the first and second scenarios, respectively.}
\label{fig2}
\end{figure*}

 As per Figure \ref{fig2}, not surprisingly, on the average the implementing time of Student's $t$ model is less than that of the S$\alpha$S model. This is due to this fact that the associated PDF and posterior expectation needed for implementing the EM algorithm in the case of the Student's $t$ model {\color{blue}{are expressed in closed forms}}. However, good news is that, more than 50\% of the execution times correspond to the S$\alpha$S model are less the execution times correspond to the Student's $t$ model (right subfigure of first row in Figure \ref{fig2}). It is important to mention that for fitting the mixture of Student's $t$ model, package \verb+mixsmsn+ assumes the same degrees of freedom for all components. But, our proposed model assumes all the $\alpha_k$s are distinct. Hence, the CML-step within the ECME algorithm associated with the Student's $t$ mixture model is approximately ${\text{K}}$ times as fast as the CML-step for the ECME algorithm proposed in this work for S$\alpha$S mixture model. We ignore this distinction, in favor of Student's $t$ mixture model.
\par As per the second row of Figure \ref{fig2}, naturally the S$\alpha$S model gives better (smaller) AIC in second scenario (right subfigure of second row in Figure \ref{fig2}) since simulated data are coming form this family. But, we know that under the first scenario (left-hand side subfigre), simulated data are also coming from Student's $t$ mixture model with $\nu=1$ degree of freedom. However, the S$\alpha$S model seems to show slightly better performance (smaller AIC). Noticeably, as it is seen from third row of Figure \ref{fig2}, under the first scenario the S$\alpha$S provides concentrated and also on the average higher ARI values meaning that the S$\alpha$S mixture model, in general, works better than the Student's $t$ mixture model under both scenarios.
\par For real data analysis, we look at the set of data was reported by the US National Center for Health Statistics in 1999 through a survey in which individuals were interviewed in their home annually and completed the health examination questionnaire. Herein, we are willing to fit a two-component S$\alpha$S mixture model to $n=2107$ observations of body mass index (BMI- ${\text{kg/m}}^2$) variable among the eight variables of this survey. This set of data has been used to demonstrate the performance of the skewed normal and skewed Student's $t$ mixture models, see \cite{lin2007robust,basso2010robust}. Results of fitting, shown in Table \ref{tab1}, reveal that the observations within the first component tends to follow a non-Gaussian distribution. The SE of the estimators in this table is computed using method described in Subsection \ref{se}. More investigations, by fitting mixture of Student's $t$ and its skewed extension, show that difference between execution time of the Student's $t$ and S$\alpha$S mixture models is not significant. The corresponding execution times\footnote{{\small{The characteristics of the machine's CPU and its memory are: Intel(R) Core(TM) i7-7500U CPU 2.90 GHz and RAM is 8.0 GB.}}} (and AIC) for mixture of skewed Student's $t$, Student's $t$, and S$\alpha$S are: 33.13 (13737.64), 24.55 (13783.61), 22.18 (13784.72). As it is seen, not surprisingly, the skewed Student's $t$ provides better fit. Among the two symmetric mixture models, mixture of S$\alpha$S gives better fit, but with a slightly larger execution time. 
\par It is worth to note that, while fitting above three mixture models to simulated and real data in this comparison study, we set the same stopping criteria and the same settings for determining initial values using the kmeans algorithm. {\color{blue}{Morover, we assume that sample size $n=2107$ is large enough and so the SE's reported in Table \ref{tab1} computed based on the inverted OFI matrix are accurate as expected.}} 
\begin{table}[!h]
\caption{Summary results of fitting two-component S$\alpha$S mixture model to BMI data.}
\centering{
\begin{tabular}{ccccccccc} 
\cline{1-9}
        &       \multicolumn{8}{c}{Parameter} \\ \cline{2-9} 
  & ${\omega}_{1}$& ${\omega}_{2}$&${\alpha}_{1}$& ${\alpha}_{2}$&${\gamma}_{1}$&${\gamma}_{2}$&${\delta}_{1}$&${\delta}_{2}$\\ \cline{1-9}
Estimator &0.5595& 0.4405& 1.8161 &1.9998 &3.6524 &1.5164 &33.1271 &21.5606\\
SE          &0.0203& {\color{blue}{0.0203}}& 0.0482 &0.1256 &0.1448 &0.0540 &0.2581   & 0.0954\\
\hline\hline		
\end{tabular}}
\label{tab1}
\end{table}  
\subsubsection{Extension to multivariate case}
Fortunately, the idea for fast implementing the ECME algorithm in Section \ref{mle} for the finite mixture of univariate S$\alpha$S distributions can be extended to the multivariate case. As the preliminary step, we need to represent the posterior expectation in (\ref{eik3}) for the multivariate case. In multivariate case, we may utilize the Jacobian of vector-valued PDF $f(\bm y \vert \bm \theta)$ at ${\bm y}^{\top}=(y_1,\cdots,y_p)$ defined as \citep[pp. 260]{jamshidian2000standard}:
 \begin{align*}
D_{j}(\epsilon)=\frac{f(\bm y + \epsilon {\bm u}^{(j)}\vert \bm \theta)-f(\bm y \vert \bm \theta)}{\epsilon},
\end{align*}
where ${\bm u}^{(j)}$ is a vector with its $j$th element equal to one while the others are zero. For a given vector ${\bm \epsilon}^{\top}=(\epsilon_1,\cdots,\epsilon_p)$ of small positive values $\epsilon_j$, we define numerical evaluation for the Jacobian of $f({\bf y} \big \vert {\bm \theta})$ at ${\bm y}$ as
 \begin{align*}
D({\bm \epsilon})=\bigl[D_{1}(\epsilon_{1}),\cdots,D_{p}(\epsilon_{p})\bigr].
\end{align*}
Using numerical approximation $D({\bm \epsilon})$ given above, we can represent the posterior expectation (\ref{eik3}) within the E-step of ECME algorithm when computing the MLE of sub-Gaussian $\alpha$-stable distribution, as a multivariate extension of S$\alpha$S distribution. This part ends with a brief discussion on how to apply the approach described in Section \ref{mle} for the sub-Gaussian $\alpha$-stable distribution. Let random vector $\boldsymbol{Y}^{\top}=(Y_1,\cdots,Y_p)$ follow a sub-Gaussian $\alpha$-stable distribution, the CHF of ${\bm Y}$ is, see \citep{taqqu1994,nolan2013}:
\begin{equation}\label{ch2}
{\color{blue}{\exp\bigl\{ i \langle {\boldsymbol{t}}, {\boldsymbol{Y}}  \rangle\bigr\}}}=\exp\Bigl\{- \bigl( {{\boldsymbol{t}}}^{\top} \Gamma {\boldsymbol{t}} \bigr)^{\frac{\alpha}{2}} +i \langle {\boldsymbol{t}}, {\boldsymbol{\delta}} \rangle \Bigr\},
\end{equation}
where $\Gamma$ is the positive definite scale matrix, ${\boldsymbol{\delta}}$ is  the location vector, and $\langle \cdot , \cdot \rangle$ denotes the inner product in $\mathbb{R}^{p}$. The random vector ${\bm Y}$ with CHF (\ref{ch2}) admits representation $\bm Y=\sqrt{2 U}\Gamma^{1/2} \bm Z+ \bm \delta$ where $\Gamma^{1/2}$ is the Cholesky decomposition of the positive definite scale matrix $\Gamma$. Furthermore, $U$ follows a P$\alpha$S distribution that is independent of random vector $\bm Z$ consisting of $p$ independent standard Gaussian random variables. The PDF of ${\bm Y}$ has integral representation given by
\begin{align*}
f({\bm y}\vert \bm \theta)=\int_{0}^{\infty}\frac{({\color{blue}{4}}\pi u)^{-\frac{p}{2}}}{\vert \Gamma\vert^{\frac{1}{2}}}\exp\Bigl\{-\frac{(\bm y -\bm \delta)^{\top}\Gamma^{-1}(\bm y -\bm \delta)}{4u}\Bigr\}h(u\vert \alpha) du,
\end{align*}
${\bm \theta} =(\alpha,\Gamma,\bm \delta)$. It is easy to check that
\begin{align*}
\frac {\partial}
{\partial {\bm y}} ({\bf y}-{\bm \delta})^{\top} { \Gamma}^{-1}
({\bf y}-{\bm \delta}\bigr)
&=2{ \Gamma}^{-1} ( {\bf y}-{\bm \delta}).
\end{align*}
Hence
\begin{align}\label{multi-diff-y}
\frac {\partial f({\bm y}\vert \bm \theta)}{\partial {\bm y}}=-\frac{{ \Gamma}^{-1} ( {\bf y}-{\bm \delta})}{2}
\int_{0}^{\infty}\frac{u^{-\frac{p}{2}-1}}{(2\pi )^{\frac{p}{2}}\vert \Gamma\vert^{\frac{1}{2}}}\exp\Bigl\{-\frac{(\bm y -\bm \delta)^{\top}\Gamma^{-1}(\bm y -\bm \delta)}{4u}\Bigr\}h(u\vert \alpha) du.
\end{align}
Dividing both sides of (\ref{multi-diff-y}) by $f({\bm y}\vert \bm \theta)$, we have
\begin{align}\label{dl}
\frac {\partial \log f({\bm y}\vert \bm \theta)}{\partial {\bm y}}=-\frac{{ \Gamma}^{-1} ( {\bf y}-{\bm \delta})}{2}\times E\bigl(U^{-1}\big \vert \bm y\bigr),
\end{align}
or equivelently
\begin{align*}
DL(\bm \epsilon)=\Delta \times E\bigl(U^{-1}\big \vert \bm y\bigr).
\end{align*}
where $j$th member of vector $DL(\bm \epsilon)=[DL( \epsilon_{1}),\cdots,DL( \epsilon_{p})]^{\top}$ is the partial numerical derivative of $\log f({\bm y}\vert \bm \theta)$ with respect to $y_{j}$ (for $j=1,\cdots,p$) and $\Delta$ is a vector of the same length defined as $\Delta=-\Gamma^{-1} ( {\bf y}-{\bm \delta})/2$. It is not hard to see hat
\begin{align}\label{eik4}
E\bigl(U^{-1}\big \vert \bm y\bigr)=\frac{DL(\epsilon_{j})}{\Delta_{j}}, \qquad \forall j \in \{1,\cdots,p\}.
\end{align}
We note that the $j$th marginal of each sub-Gaussian $\alpha$-stable random vector $\bm Y$ with CF (\ref{ch2}) follows $S(\alpha,0,\gamma_{j,j},\delta_{j})$ where $\gamma_{j,j}$ is the square root of the $(j,j)$th entry of scale matrix $\Gamma$ and $\delta_{j}$ is the $j$th element of location vector $\bm \delta$. Hence, for a given observed vector $\bm y$, (\ref{eik4}) can be represented as
\begin{align}\label{eik5}
E\bigl(U^{-1}\big \vert   {\color{blue}{y_{j}}}  \bigr)=\frac{f(y_{j}+\epsilon_{j}\vert \bm \theta)-f(y_{j}\vert \bm \theta)}{\epsilon_{j}\times f({ y}_{j}\vert \bm \theta)\times \Delta_{j}}, \qquad \forall j \in \{1,\cdots,p\},
\end{align}
where $\bm \theta^{\top}=(\alpha,\gamma_{j,j},\delta_{j})$. Finding the MLE of sub-Gaussian $\alpha$-stable distribution using an ECME algorithm in which the expected posterior (\ref{eik5}) is obtained in such a way as to (\ref{eik}) is much faster than the MCEM algorithm proposed in \cite{teimouri2018parameter}.  
\section{Conclusion}\label{con}
Using an extension of the expectation-maximization (EM) algorithm, referred to as the ECME algorithm, the maximum likelihood estimator for the parameters of the finite mixture of symmetric $\alpha$-stable (S$\alpha$S) distributions can be found much faster than the existing Monte Carlo EM (MCEM) algorithm. The key distinction between implementing the ECME and MCEM algorithms for  S$\alpha$S distribution is that, the E-step of the MCEM algorithm cannot be presented {\color{blue}{in closed form}}, while the E-step of the ECME algorithm can be {\color{blue}{computed quickly since the posterior expectation in the E-step is expressed}} in terms of the probability density function (PDF) of S$\alpha$S distribution and its derivative. To this end, we propose a method that evaluates the PDF of S$\alpha$S distribution quickly. Results, in the single-component case, show that the proposed estimators of scale and location parameters are better than estimators of these parameters provided by other three well-known competitors. More analyses, by simulating from three-component S$\alpha$S mixture model, demonstrate that although execution times correspond to the Student's $t$ mixture model are, in general, smaller than S$\alpha$S mixture model, but differences are not significant. Furthermore, the latter works as well as the Student's $t$ and skewed Student's $t$ mixture models in terms of the model selection criteria such as Adjusted Rand index and Akaike information. The real data application reveals that the ECME algorithm in this work is almost as fast as that for the Student's $t$ for modelling a two-component univariate data of size $n=2107$. It is shown that the proposed method in this work can be easily extended to the multivariate case. As a possible future work, we aim to extend the suggested idea in this study for fast implementing of the finite mixture of skewed $\alpha$-stable distributions, a more flexible model with application in robust clustering. The R code used for this study is available by request to authors. 
\appendix
\begin{verbatim}
\end{verbatim}
\section{Observed Fisher information matrix}\label{app1}
Herein, we describe how to obtain $\widehat{\bf h}_{i}$. We strat with the partial derivative of $\ell({\bm \Psi}\big \vert y_{i})$ with respect to the mixing proportion $\bm{\omega}$. Evidently, from (\ref{mixture-pdf}), we have
\begin{align}\label{ofi-omega}
\displaystyle
s^{\omega_{k}}_{i}=\frac{\partial \ell({\bm \Psi}\big \vert y_{i})}{\partial {\omega}_{k}}
=&
\displaystyle
\frac{f\bigl({y}_{i} \big \vert {\bm \theta}_k \bigr)}{g\bigl({y}_{i}\big \vert {\bm \Psi} \bigr)},\qquad k=1,\cdots,{\text{K}}.
\end{align}
Furthermore, for partial derivative of $\ell({\bm \Psi}\big \vert y_{i})$ with respect to $\delta_{k}$, we have
\begin{align}\label{ofi-delta0}
\displaystyle
s^{\delta_{k}}_{i}=\frac{\partial \ell({\bm \Psi}\big \vert y_{i})}{\partial {\delta}_{k}}=&
\displaystyle
\frac{\omega_k}{g\bigl({y}_{i}\big \vert {\bm \Psi} \bigr)}
\times \frac{\partial}{\partial {\delta}_{k}}
f\bigl({y}_{i} \big \vert {\bm \theta}_k \bigr).
\end{align}
Since
$\partial f\bigl(y_{i}\big \vert \boldsymbol{\theta}_{k}\bigr)/\partial y_{i}=-\partial  f\bigl(y_{i}\big \vert \boldsymbol{\theta}_{k}\bigr)/\partial \delta_{k},$
it follows from (\ref{eik3}) that
\begin{align*}
E_{ik}=&\frac{2\gamma^{2}_{k}}{\bigl( y_{i}-\delta_{k}\bigr)f\bigl(y_{i}\big \vert \boldsymbol{\theta}_{k}\bigr)}\times \frac{\partial f\bigl(y_{i}\big \vert \boldsymbol{\theta}_{k}\bigr)}{\partial \delta_{k}},\qquad y_{i} \neq \delta_{k}.
\end{align*} 
Hence, expression in (\ref{ofi-delta0}) can be written in terms of $E_{ik}$ as
\begin{align}\label{ofi-delta}
\displaystyle
s^{\delta_{k}}_{i}=&\frac{\omega_k }{g\bigl({y}_{i}\big \vert {\bm \Psi} \bigr)}
\times \frac{( y_{i}-\delta_{k})f\bigl(y_{i}\big \vert \boldsymbol{\theta}_{k}\bigr)E_{ik}}{2\gamma^{2}_{k}}.
\end{align}
For computing $s^{\gamma_{k}}_{i}=\ell({\bm \Psi}\big \vert y_{i})/{\partial{\gamma}_{k}}$, it follows from (\ref{mixture-pdf}) and (\ref{f-rep}) that 
\begin{align}\label{ofi-gamma}
\displaystyle
s^{\gamma_{k}}_{i}=&
\displaystyle
\frac{\omega_k}{g\bigl({y}_{i}\big \vert {\bm \Psi} \bigr)}
\times\frac{\partial}{\partial {\gamma}_{k}}
 f\bigl({y}_{i} \big \vert {\bm \theta}_k \bigr)\nonumber\\
=&\frac{\omega_k}{g\bigl({y}_{i}\big \vert {\bm \Psi} \bigr)}\times\Bigl[-\frac{f\bigl(y_{i}\big \vert \boldsymbol{\theta}_{k}\bigr)}{{\gamma}_{k}}+\frac{(y_{i}-\delta_{k})^{2}f\bigl(y_{i}\big \vert \boldsymbol{\theta}_{k}\bigr)E_{ik} }{2\gamma^{3}_{k}} \Bigr].
\end{align}
Finally, since $h(u_{i}\big \vert {\alpha}_{k})$ has not {\color{blue}{closed form expression}}, we prefer to compute the partial derivative $\partial \ell({\bm \Psi}\big \vert y_{i})/\partial {\alpha}_{k}$ numerically as follows.
\begin{align}\label{ofi-alpha}
\displaystyle
s^{\alpha_{k}}_{i}=&
\displaystyle
\frac{\omega_k}{g\bigl({y}_{i}\big \vert {\bm \Psi} \bigr)}
\times \frac{\partial}{\partial {\alpha}_{k}}
f\bigl({y}_{i} \big \vert {\bm \theta}_k \bigr)\nonumber\\
=&\frac{\omega_k}{g\bigl({y}_{i}\big \vert {\bm \Psi} \bigr)}\times\Bigl[\frac{f\bigl(y_{i}\big \vert \alpha_{k}+\epsilon,\gamma_{k},\delta_{k}\bigr)-f\bigl(y_{i}\big \vert \alpha_{k}-\epsilon,\gamma_{k},\delta_{k}\bigr)}{2\times \epsilon }\Bigr],
\end{align}
for $\epsilon=0.005$. {{\color{blue}{It is worth to note that if, in (\ref{ofi-alpha}), we have $\alpha_{k}+\epsilon>2$, then we set $\alpha_{k}+\epsilon=2$ and hence $\alpha_{k}-\epsilon=2-\epsilon$.}}} Computing RHS of (\ref{ofi-omega}), (\ref{ofi-delta}), (\ref{ofi-gamma}), and (\ref{ofi-alpha}) whenever the last iteration of the ECME algorithm is replaced with all parameters, then the vector $\widehat{\bf s}^{\top}_{i}$ is constructed as
\begin{align}\label{si}
\widehat{\bf s}^{\top}_{i}=(s^{\widehat{\omega_{1}}}_{i},\cdots,s^{\widehat{\omega_{{\text{K}}}}}_{i},s^{\widehat{\alpha_{1}}}_{i},\cdots,s^{\widehat{\alpha_{{\text{K}}}}}_{i},s^{\widehat{\gamma_{1}}}_{i},\cdots,s^{\widehat{\gamma_{{\text{K}}}}}_{i},s^{\widehat{\delta_{1}}}_{i},\cdots,s^{\widehat{\delta_{{\text{K}}}}}_{i}), 
\end{align}
for $k=1,\cdots,{\text{K}}$ and $n=1,\cdots,n$.
 \begin{itemize}
\item Funding: This research received no funding.
\item Conflicts of Interest: The authors declare no conflict of interest.
\item Institutional Review Board Statement: Not applicable.
\item Informed Consent Statement: Not applicable.
\item Acknowledgments: The authors thank anonymous referees and the academic editor for their constructive and very useful comments and suggestions on an earlier manuscript which led to a
substantial improvement.
\end{itemize}
\section{R code}\label{app2}
The codes written in \verb+R+ environment for computing the ML estimator for the finite mixture of S$\alpha$S distributions.
{\tiny{
\begin{verbatim}
mixsas_fit <- function(y, K, start = NULL, se = FALSE, epsilon = 0.005, max_iter = 100, 
iter_kmeans = 20, loglike_ratio_tol = 1e-5, iter_stoch = 20)
{
	n <- length(y)
	n_par <- 4*K - 1 
	loglike <- rep(NA, max_iter)
	n_label <- rep(NA, K)
	colsum_tau_ik <- omega <- alpha <- gamma <- delta <- rep(NA, K)
	Ei <- pdf_k <- tau_ik <- matrix(NA, nrow = n, ncol = K)
	if( is.null(start) )
	{
		J <- ifelse( K == 1, 1, iter_kmeans); j <- 1
		omega0 <- alpha0 <- gamma0 <- delta0 <- matrix(0, nrow = J, ncol = K)
		loglike0 <- rep(0, J);
		n_label <- rep(NA, K)
			while(j <= J)
			{
				k_means <- kmeans(y, K)
				label <- k_means$cluster
 				tab <- table(label)
					if( all(tab >= 3) )
					{
						for(k in 1:K)
						{
							y_k <- y[ label == k ]; n_label[k] <- length( y_k )
							omega0[j, k] <- n_label[k]/n
							delta0[j, k] <- median(y_k) 
							y_k0 <- abs(y_k - delta0[j, k])
							y_k0 <- y_k0[y_k0 != 0]
							mean_log <- mean( log(y_k0) )
							var_log <- var( log(y_k0) )
							alpha0[j, k] <- min(1/sqrt( abs(6*var_log/pi^2 - 1/2) ), 1.9)
							gamma0[j, k] <- exp( mean_log - 0.57721*(1/alpha0[j, k] - 1) )
						}
						p1 <- sapply(1:K, function(k) omega0[j, k]*dstab(y, c(alpha0[j, k], gamma0[j, k], delta0[j, k]) ) )
						loglike0[j] <- sum ( log( apply(p1, 1, sum) ) )
						j <- j + 1	
					}
			}
		ind   <- which.max(loglike0)
		omega <- omega0[ind, ]; alpha <- alpha0[ind, ]
		gamma <- gamma0[ind, ]; delta <- delta0[ind, ]
		loglike_start0 <- loglike0[ind]; loglike_base <- 10e10
	}else{
			if(K == 1)
			{
				alpha <- start[1]; gamma <- start[2]; delta <- start[3]
				p1 <- dstab(y, c(alpha, gamma, delta) )
				loglike0 <- sum( log( p1 ) )
			}else{
				omega <- start[1:K]; alpha <- start[(K+1):(2*K)]; gamma <- start[(2*K+1):(3*K)]
      			delta <- start[(3*K+1):(4*K)]
				n_label <- n*omega
				stopifnot("sum of mixing proportions must be one."= sum(omega) == 1 ) 
				if( any(n_label < 3) ){cat("Choose another starting value or change number of components.\n"); break}
				p1 <- sapply(1:K, function(k) omega[k]*dstab(y, c(alpha[k], gamma[k], delta[k]) ) )
				loglike0 <- sum( log( apply(p1, 1, sum) ) )
			}
	 		loglike_start0 <- loglike0; loglike_base <- 10e10
	}
	iter <- 1; loglike_ratio <- 1;
	while( (loglike_ratio > loglike_ratio_tol) && (iter <= max_iter) )
	{
			p1 <- sapply(1:K, function(k) omega[k]*dstab(y, c(alpha[k], gamma[k], delta[k]) ) )
			p1_row <- apply(p1, 1, sum)
			tau_ik <- t( sapply(1:n, function(i) p1[i,]/p1_row[i]) )
			label <- apply( tau_ik, 1, which.max ) 
			if(K == 1) { colsum_tau_ik <- n }else{ colsum_tau_ik <- apply(tau_ik, 2, sum) }
			omega <- colsum_tau_ik/n
			n_label <- floor(colsum_tau_ik)
		if( any(n_label < 3) ){cat("Choose another starting value or change number of components.\n"); break}
		observed_like <- rep(0, n)
		for(k in 1:K)
		{
			y_sk  <- (y - delta[k])/gamma[k]
			pdf_k[, k] <- dstab(y, c(alpha[k], gamma[k], delta[k]))
			E_ik  <- -2*gamma[k]/y_sk*(dstab(y + epsilon, c(alpha[k], gamma[k], delta[k])) - 
				dstab(y - epsilon, c(alpha[k], gamma[k], delta[k])) )/(2*epsilon*pdf_k[, k])
			E_ik[is.nan(E_ik*E_ik/E_ik)  ] <- 0
			Ei[, k] <- E_ik
			delta[k] <- sum( y*tau_ik[, k]*E_ik )/sum( tau_ik[, k]*E_ik )
				if( n_label[k] <= 20 )
				{
					for(k0 in 1:4)
					{
						out0 <- prof_alpha(y[label == k], alpha[k], gamma[k], delta[k], iter_stoch)
						alpha[k] <- out0$alpha_hat; gamma[k] <- out0$gam_hat
					}
				}else{
					gamma[k] <- sqrt( sum( (y - delta[k])^2*tau_ik[, k]*E_ik )/( 2*colsum_tau_ik[k] ) ) 
					margin_log_like <- function(x) -sum( dstab( y[label == k], c(x, gamma[k], delta[k]), log = TRUE) )
					out <- suppressWarnings( optimize( margin_log_like, c(0.2, 1.9999) ) )
					alpha[k] <- out$minimum
				}
			observed_like <- observed_like + omega[k]*pdf_k[, k]
		}
			loglike[iter] <- sum( log( observed_like ) )
			loglike_ratio <- abs( loglike[iter]/loglike_base - 1 )
			AIC <- 2*n_par - 2*loglike[iter]
			cat( "The log_likelihood at iteration", iter,"is: ", loglike[iter],  "\n" )
			loglike_ratio_tol <- ifelse( min(n_label) > 20, loglike_ratio_tol, 1e-4 )
			if(iter > 3) loglike_base <- loglike[iter]
			iter <- iter + 1
	}
	if( se == TRUE )
	{
		y_std <- sapply(1:K, function(k) (y - delta[k])/gamma[k] )
		pdf_Ei <- pdf_k*Ei
		diff_alpha <- matrix(NA, nrow = n, ncol = K)
		epsilon_a <- 0.01
		for(k in 1:K)
		{
			if( alpha[k] < 1.99 )
			{
				diff_alpha[, k] <- ( dstab(y, c(alpha[k] + epsilon_a, gamma[k], delta[k]), log=FALSE, k=30)-
						    	dstab(y, c(alpha[k] - epsilon_a, gamma[k], delta[k]), log=FALSE, k=30) )/(2*epsilon_a)
			}else{
				diff_alpha[, k] <- ( dnorm(y, mean = delta[k], sd = sqrt(2)*gamma[k])-
						    	dstab(y, c(1.98, gamma[k], delta[k]), log=FALSE, k=30) )/(2*epsilon_a)
			}
		}
		K0 <- K
		si_omega <- 1/observed_like*pdf_k[, 1:K0]
		si_alpha <- 1/observed_like*matrix(omega, n, K, byrow = T)*diff_alpha
		si_gamma <- 1/observed_like*matrix(omega/gamma, n, K, byrow = T)*( -pdf_k + y_std^2*pdf_Ei/2 )
		si_delta <- 1/observed_like*matrix(omega/gamma, n, K, byrow = T)*( y_std*pdf_Ei/2 )
			if(K == 1)
			{
				S <- matrix( cbind(si_alpha, si_gamma, si_delta), nrow = n, ncol = 3)
				Sum_S <- matrix(0, nrow = 3, ncol = 3)
				for(i in 1:n) Sum_S <- Sum_S + tcrossprod(S[i,])
				SE <- sqrt( diag(solve(Sum_S, tol = 10^-100)) )
				out1 <- list()
				out1$alpha <- alpha
				out1$alpha_SE <- SE[1]
				out1$gamma <- gamma
				out1$gamma_SE <- SE[2]	
				out1$delta <- delta
				out1$delta_SE <- SE[3]
				out2 <- list( estim = out1, AIC = AIC, log_like = c(loglike_start0,loglike[1:(iter-1)]) )
			}else{
				S <- matrix( cbind(si_omega, si_alpha, si_gamma, si_delta), nrow = n, ncol = K0 + 3*K)
				Sum_S <- matrix(0, nrow = K0 + 3*K, ncol = K0 + 3*K)
				for(i in 1:n) Sum_S <- Sum_S + tcrossprod(S[i,])
				SE <- sqrt( diag(solve(Sum_S, tol = 10^-100)) )
				out1 <- list()
				out1$omega <- omega
				out1$omega_SE <- SE[1:K0]
				out1$alpha <- alpha
				out1$alpha_SE <- SE[(K0+1):(K0+K)]
				out1$gamma <- gamma
				out1$gamma_SE <- SE[(K0+K+1):(K0+2*K)]	
				out1$delta <- delta
				out1$delta_SE <- SE[(K0+2*K+1):(K0+3*K)]
				out2 <- list( label = label, estim = out1, AIC = AIC, log_like = c(loglike_start0,loglike[1:(iter-1)]) )
			}
	}else{
		if(K == 1)
		{
				out1 <- list()
				out1$alpha <- alpha
				out1$gamma <- gamma
				out1$delta <- delta
				out2 <- list(estim = out1, AIC = AIC, log_like = c(loglike_start0,loglike[1:(iter-1)]) )
		}else{
				out1 <- list()
				out1$omega <- omega
				out1$alpha <- alpha
				out1$gamma <- gamma
				out1$delta <- delta
		out2 <- list( label = label, estim = out1, AIC = AIC, log_like = c(loglike_start0,loglike[1:(iter-1)]) )
		}
	}
return(out2)
}
##################################################
prof_alpha <- function(y, alpha, gamma, delta, m)
{
	maxim_a <- maxim_g <- rep(0, m)
	y1 <- c(y - delta)/gamma
	#y1 <- y0[y0 != 0] 
	n1 <- length(y1)
	y1 <- y1/sqrt( rexp(n1) )
	z0 <- rep(0, n1)
	for(k in 1:m)
	{
		for (i in 1:n1)
		{
 			y2 <- y1[i]
 			j <- 1
 				while(j < 2)
				{
 					w <- rweibull(1, shape = alpha, scale = 1)
 					up <- exp(-0.5)/(sqrt(2*pi)*abs(y2))
 					u <- runif(1)
 					if (u < exp( dnorm(y2, mean = 0, sd = sqrt(2)*gamma/w, log = T) - log(up) ) )
 					{
						z1 <- w
 						j  <- j + 1
					}
				}
 			z0[i] <- z1
		}
		obj0 <- function(x) sum( -log(x) -(x - 1)*log(z0) + z0^x )
		out  <- optimize(obj0, c(0.2, 1.999) )
		maxim_a[k] <- out$minimum
		maxim_g[k] <- sqrt( sum(y1^2*z0^2)/(2*n1) )
	}
list( alpha_hat = mean(maxim_a), gam_hat = mean(maxim_g) )
}
##################################################
# dstab computes the pdf of symmetric alpha-stable distribution.
dstab <- function(x, par, log = FALSE, k=30) # par includes alpha, gamma, and delta
{
	#k <- 15
	A <- diag(0, k)
	ia <- seq(0, k - 2)
	a_n <- (ia + 1)/(2*ia + 1)
	ic <- ia + 1
	c_n <- ic/(2*ic + 1)
	A[row(A) - col(A) == 1] <- A[row(A) - col(A) == -1] <- sqrt( a_n*c_n )
	A_eigen <- eigen(A)
	node <- A_eigen$values
	w <- 2*( A_eigen$vector[1, ] )^2
	a <- par[1]; s <- par[2]; m <- par[3]; n <- length(x)
	PDF <- rep(NA, n); let <- !( is.na(x) | abs(x) == Inf )
	y <- x[let]; z <- (y - m)/s; az <- abs(y - m)/s; n <- length(z)
	PDF <- rep(NA, n)
	if( abs(a - 1) < 0.005 )
	{
		PDF <- dt(z, df = 1)/s
	}else{
		up_tol  <- 50
		low_tol <- 4e-08
		j <- ifelse( abs(a - 1) < 0.03, 80, 55 )
		k  <- seq(1, j)
		j2 <- ifelse(a < 0.5, 2, 150)
		k2 <- seq(1, j2, 2)
		up <- if( (a > 1.1 || a < 0.3) ){ up <- pi/2 }else{ up <- 1.55 }
		ex1 <- ifelse( a > 1.02, 2*a, a)
		ex2 <- 0.8*a
		L  <- max(0, (a*exp(lgamma(a*j + a) - lgamma(a*j + 1)))^(1/a) + ex1)
		U  <- max(0,  a*exp(lgamma(j/a + 1) - lgamma(j/a + 1/a))      - ex2)
			if( (a > 1.005 & a <= 1.02) )
			{
				L <- 3; U <- 0.05
			}else if( (a < 0.995 & a >= 0.98) )
			{
				L <- 0.99; U <- 0.25
			}
		let_L <- which(az > L)
		z_L <- z[ let_L ]
		let_U <- which(az < U)
		z_U <- z[ let_U ]
		let_O <- which( (az >= U & az <= L) )
		z_O <- z[ let_O ]
		n_U <- length(z_U)
		n_L <- length(z_L)
		n_O <- n - n_U - n_L
		if( length(let_O) >= 1 )
		{
			for(i in let_O)
			{
			low <- ifelse(a < 0.99, 0, min( 10e-16, up_tol*az[i]^(a/(1-a)), 
				 low_tol*az[i]^(a/(1-a)) ) )
			low <- ifelse( (a > 0.99 & a <1), 0.05, low)
			v1  <- function(u)(1/sin(a*u))^(a/(a-1))*cos((a-1)*u)*
				 cos(u)^(1/(a-1)) - up_tol*az[i]^(a/(1-a))
			v2  <- function(u)(1/sin(a*u))^(a/(a-1))*cos((a-1)*u)*
				 cos(u)^(1/(a-1)) - low_tol*az[i]^(a/(1-a))
			a0  <- uniroot(v1, lower = low, upper = up)$root
			b0  <- uniroot(v2, lower = low, upper = up)$root
			d0  <- abs(b0 - a0)
			x   <- d0 *(node + 1)/2 + min(a0, b0)
			out <- d0/2*sum(a/(pi*abs(a-1)*az[i]*s)*w*az[i]^(a/(a-1))*
				(1/sin(a*x))^(a/(a-1))*	cos((a-1)*x)*cos(x)^(1/(a-1))*
				exp(-az[i]^(a/(a-1))*(1/sin(a*x))^(a/(a-1))*
				cos((a-1)*x)*cos(x)^(1/(a-1))))
			PDF[i] <- ifelse(d0 == 0, gamma(1 + 1/a)/pi, out)
				}
			}
				if( length(let_L) >= 1 )
				{
				PDF[let_L] <- sapply(let_L,function(i) 1/(pi*az[i]*s)*
					sum( (-1)^(k-1)*exp(lgamma(a*k+1)-lgamma(k+1))*
					az[i]^(-a*k)*sin(k*pi/2*a) ) )
				}
				if( length(let_U) >= 1 )
				{
				PDF[let_U] <- sapply(let_U,function(i) 1/(pi*az[i]*s)*
					sum( (-1)^(k2-1)*exp(lgamma(k2/a+1)-lgamma(k2+1))*
					az[i]^k2*sin(k2*pi/2) ) )
				}
	} 
	PDF[az == 0] <- gamma(1 + 1/a)/pi
if( log == TRUE ) PDF[let] <- log( PDF[let] )
return(PDF)
}
\end{verbatim}
}}
\bibliographystyle{apalike}
\bibliography{ref}

\end{document}